\documentclass[12pt]{amsart}

\usepackage[T1]{fontenc}
\usepackage[utf8]{inputenc}
\usepackage{amsmath,amsthm,amssymb,amsfonts}
\usepackage{enumerate}
\usepackage{mathrsfs}
\usepackage{hyperref}
\usepackage[expansion=false]{microtype}
\usepackage{array}

\allowdisplaybreaks
\hypersetup{colorlinks=true,linkcolor=blue,citecolor=blue,urlcolor=blue}

\numberwithin{equation}{section}
\newtheorem{thm}{Theorem}[section]
\newtheorem{lem}[thm]{Lemma}
\newtheorem{prop}[thm]{Proposition}
\newtheorem{cor}[thm]{Corollary}
\newtheorem{mainthm}{Theorem}

\theoremstyle{definition}

\theoremstyle{remark}
\newtheorem{rem}[thm]{Remark}
\newtheorem{ex}[thm]{Example}

\newcommand{\Cp}{\mathbb{C}_p}
\newcommand{\Qp}{\mathbb{Q}_p}
\newcommand{\Zp}{\mathbb{Z}_p}
\newcommand{\OO}{\mathcal{O}_{\mathbb{C}_p}}
\newcommand{\NN}{\mathbb{N}_0}
\newcommand{\calD}{\mathcal{D}}
\newcommand{\calC}{\mathcal{C}}
\newcommand{\norm}[1]{\lVert #1\rVert}
\newcommand{\dist}{\operatorname{dist}}

\begin{document}

\title[Arithmetic spectral bands and analytic flows]{Arithmetic spectral bands of a $p$-adic oscillator
and analytic flows on a Tate algebra}
\author{Su Hu}
\address{Department of Mathematics, South China University of Technology,
Guangzhou, Guangdong 510640, China}
\email{mahusu@scut.edu.cn}

\author{Min-Soo Kim$^{*}$}
\address{Department of Mathematics Education, Kyungnam University, Changwon,
Gyeongnam 51767, Republic of Korea}
\email{mskim@kyungnam.ac.kr}
\thanks{$^{*}$Corresponding author.}


\begin{abstract}
We determine the classical spectrum of the oscillator
$G=\lambda_c\partial_x^2-dx^2$ on the Tate algebra $T_R$ over $\Cp$ for odd $p$,
where $\lambda_c,d\in\Cp^\times$, $R>0$ and $u=|d/\lambda_c|_p R^4<r_p^2$ with
$r_p=p^{-1/(p-1)}$. It is a closed metric neighbourhood of $\omega\Zp$,
$\omega^2=\lambda_c d$. A uniform estimate for truncated valuations gives its
radius and the successive splittings into disjoint discs as $u$ increases past
$r_p^4$. The strict distance inequality describes the eigenvalues, each with
a two-dimensional eigenspace; at equality $G-zI$ is injective with dense
nonclosed range. If $d(z):=\dist(z,\sigma(G))$ and $\Delta$ is the width of
this tube, the resolvent norm satisfies
$\norm{(G-zI)^{-1}}\asymp(d(z)-\Delta)^{-1}$ as $d(z)\downarrow\Delta$; hence
it can grow without bound at points at positive distance from the spectrum.
The classification extends to $H=\partial_x^m+c(AI+BN_0)$ for $m$ prime to $p$.
We construct isometric actions of the closed unit disc by interpolating moments
of normalized bounded measures on $\Zp$: each orbit is rigid analytic up to
the critical translation radius, a first moment decides whether a single
operator-norm-convergent power series exists on the closed unit disc, and the
induced action on potentials is linear precisely for Dirac measures. Contracting
a bidisc Tate kernel against a bounded functional gives a completely continuous
operator on $T_R$, never a norm-convergent exponential of a bounded generator.
\end{abstract}

\maketitle
\setcounter{tocdepth}{1}
\tableofcontents

\section{Introduction}\label{sec:intro}
\subsection{Spectral geometry and evolution}\label{sec:fromkernel}

How much information about an operator on a $p$-adic disc is encoded in the
absolute values of its spectral parameters? For the quadratic oscillator
studied here, three scalars of the same absolute value can be an eigenvalue,
a point of the approximate point spectrum that is not an eigenvalue, and a
resolvent point, respectively. For example, take $p=3$, $R=\lambda_c=1$,
$d=c^2$ and $v_3(c)=5/6$. With $\omega=c$, the three scalars are
\[
  4\omega,\qquad (1+\sqrt{3})\omega,\qquad \zeta\omega,
\]
where $\zeta$ is a unit whose residue lies outside $\mathbb F_3$
(Example~\ref{ex:three}). Their distances from $\omega\mathbb Z_3$, not
their absolute values, distinguish them.

The mechanism is arithmetic. Gaussian conjugation separates the eigenvalue
equation into two recurrences. Averages of truncated valuations govern
coefficient growth, but to construct a bounded resolvent we need the same
estimate on blocks with \emph{arbitrary} starting indices. When the average
drift vanishes, two different subsequences of base-$p$ digit sums distinguish
formal solutions from approximate eigenvectors. Theorem~\ref{thmB} gives the
resulting spectral classification.

The threshold has a direct counterpart in the theory of $p$-adic differential equations. Azzouz \cite{Az20} computed Berkovich spectra of constant-matrix connections on domains of the analytic line, and \cite{Az24} describes the spectrum of differential modules over completed residue fields in terms of $\Zp$-orbits. In the rank-one Euler equation $Sf'=\eta f$, the normalized convergence radius is $p^{W(t)-b_p}$ (Proposition~\ref{prop:binomial}). Our problem concerns a scalar operator on the entire Tate algebra: this radius determines the threshold, but does not by itself decide membership of formal solutions at equality or the size of the resolvent outside the spectrum.

Our second question concerns evolution on the same space. A kernel in two
variables, an exponential of a differential operator and an average of
translations give three natural candidates. We show that global analyticity
of the kernel obstructs one proposed identification, whereas interpolation of
translation averages gives a group action even when an operator-norm
exponential fails to converge. Passing from weights to potentials then raises
a separate question: when does the action remain linear?

\subsection{Path integrals and reconstruction}

In the Osterwalder--Schrader framework, Euclidean correlation functions that
satisfy the reconstruction hypotheses, including reflection positivity,
determine a Hilbert space and a nonnegative self-adjoint Hamiltonian $H$
\cite{OS}. The transfer semigroup is $e^{-tH}$, so an energy $E$ corresponds
to the transfer eigenvalue $e^{-tE}$ rather than to $E$ itself. A separate
issue is the canonical commutation relation $[\partial_x,M_x]=I$, which two
bounded operators cannot satisfy on a nonzero complex Banach space
\cite{Wintner,Wielandt}.

The choice of scalars matters in $p$-adic quantum mechanics
\cite{Volovich,VV}. Complex-valued wave functions on $\Qp$ admit the usual
Hilbert space built from real Haar measure \cite{VVV,Zelenov,Zuniga}.
Related developments include quadratic path integrals \cite{Djordjevic},
renormalization in $p$-adic field theory \cite{Abdesselam} and models on the
Bruhat--Tits tree \cite{Gubser}. Here both the scalars and the wave-function
values lie in $\Cp$, as in \cite{Khrennikov1,Khrennikov2,Albeverio}.
All spectra below are classical scalar spectra in $\Cp$; for spectral
resolutions of a special class of operators, see \cite{Vishik}.

There is no nonzero bounded translation-invariant $\Cp$-valued functional
on $C(\Zp,\Cp)$ \cite{Rooij,Schikhof}. Indeed, if the total mass is $M$,
each coset modulo $p^n$ has mass $p^{-n}M$. Boundedness forces $M=0$;
locally constant functions are dense. Applying the argument on compact open
balls gives the analogous conclusion on $C_0(\Qp,\Cp)$. Thus our kernel
construction specifies a bounded functional rather than presupposing a
normalized invariant integral.

The finite-partition construction of \cite{HK} produces a two-variable
amplitude. The block decimation of \cite{BD} acts instead on two-point
actions, and \cite{SH2} introduces a convolution group of fluctuation
measures. These operations have distinct domains. As in renormalization
theory \cite{Wilson1,Wilson2}, one must distinguish a step, its linearization
at a fixed point and an infinitesimal generator. The oscillator below is
studied directly on $T_R$.

We address four questions: (Q1) can a globally analytic kernel contracted
against a bounded functional represent a bounded-generator exponential?
(Q2) what are the spectrum and eigenspaces of the oscillator and of its
higher-order affine Euler relatives?
(Q3) how far does the fluctuation action extend, and when is its action on
potentials linear? (Q4) which of these operator classes intersect?

\subsection{Main results}
\label{sec:main}

We fix the notation used throughout. Let $p$ be an odd prime, let $\Cp$ be the
completion of an algebraic closure of $\Qp$, let $v_p$ be the valuation with
$v_p(p)=1$ and $v_p(0)=+\infty$, and let $|x|_p=p^{-v_p(x)}$. Real logarithms
of positive real numbers are written $\log_p$; the analytic $p$-adic logarithm
is written $\operatorname{Log}_p$ whenever real and $p$-adic logarithms appear
nearby. Let $R>0$ and let
\[
T_R:=\Cp\langle x/R\rangle
=\Big\{\sum_{n\ge0}a_nx^n:\ |a_n|_pR^n\to0\Big\},\qquad
\norm{f}_R:=\max_{n\ge0}|a_n|_pR^n,
\]
be the one-variable Tate algebra on the closed disc $D_R=\{z\in\Cp:|z|_p\le R\}$.
We write $D^-_s:=\{z\in\Cp:|z|_p<s\}$ for the open disc, $D(a,s):=\{z\in\Cp:
|z-a|_p\le s\}$ for the closed ball of centre $a$ and radius $s$,
$\partial^{[k]}:=\partial_x^k/k!$, and
\begin{equation}\label{eq:zp-oo}
\Zp=\overline{\NN}^{\,\Cp}=\Qp\cap D_1\subsetneq D_1=\OO:=\{z\in\Cp:|z|_p\le1\}.
\end{equation}
The spectrum used throughout consists of classical scalars in $\Cp$, not
Berkovich points. For a bounded operator $T\in L(T_R)$ we define its
\emph{power-growth radius} by
\[
\rho(T):=\lim_{n\to\infty}\norm{T^n}^{1/n}=\inf_{n\ge1}\norm{T^n}^{1/n},
\]
which exists by submultiplicativity and bounds $|z|_p$ for every
$z\in\sigma(T)$ via the Neumann series. Whenever we assert
$\rho(T)=\sup_{z\in\sigma(T)}|z|_p$, it is established by a direct estimate.
We write $\sigma_p(T)$ for the point spectrum and $\sigma_{ap}(T)$ for the
approximate point spectrum, the set of $z\in\Cp$ for which $T-zI$ is not
bounded below:
\[
\inf_{f\ne0}\frac{\norm{(T-zI)f}_R}{\norm{f}_R}=0.
\]
This definition does not require the relevant modulus to belong to
$|\Cp^\times|$.

The fundamental constants are
\[
b_p:=\frac{1}{p-1},\qquad
|n!|_p=p^{-b_p(n-s_p(n))},\qquad
r_p:=\lim_{n\to\infty}|n!|_p^{1/n}=p^{-b_p},
\]
where $s_p(n)$ is the sum of the base-$p$ digits of $n$
(Lemma~\ref{lem:legendre}). The number $r_p$ is the radius of convergence of
$e_p(z)=\sum_{n\ge0}z^n/n!$. We now state the six principal results in
concise form; full details and proofs are given in the indicated sections.
We write $A\asymp B$ for real quantities depending on the same data when each is bounded above by a positive constant multiple of the other.

The first result constructs the bounded canonical pair and identifies the
factorial deficit that replaces the Wintner--Wielandt obstruction.

\begin{mainthm}[The canonical pair and the factorial deficit]
\label{thmA}
Let $M_x$ be multiplication by $x$ and $\partial_x$ the formal derivative on
$T_R$. Both are bounded, with $\norm{M_x}=R$ and $\norm{\partial_x}=R^{-1}$,
and $[\partial_x,M_x]=I$ on $T_R$. Their classical $\Cp$-spectra are
\[
\begin{aligned}
\sigma(M_x)&=D_R,\quad \sigma_p(M_x)=\sigma_{ap}(M_x)=\emptyset;\\
\sigma(\partial_x)&=\sigma_{ap}(\partial_x)=D_{r_p/R},\quad
\sigma_p(\partial_x)=D^-_{r_p/R}.
\end{aligned}
\]
The dilation generator $N_0=x\partial_x$ has
$\sigma(N_0)=\sigma_{ap}(N_0)=\Zp\subsetneq D_1$ and $\sigma_p(N_0)=\NN$. The
factorial deficit is the identity $\norm{\partial_x^k}=|k!|_pR^{-k}$, which
gives $\rho(\partial_x)=r_p/R<R^{-1}=\norm{\partial_x}$ and
$\rho(\partial_x^2)=r_p^2R^{-2}$ (Propositions~\ref{prop:Mx} and
\ref{prop:number}, Theorem~\ref{thm:partial}).
\end{mainthm}

The spectra are discs for $M_x$ and $\partial_x$ but not for $x\partial_x$:
the spectrum of the dilation generator is $\Zp$, a compact Cantor set with
empty interior. The multiplication operator has no eigenvectors in this space.

The second result determines the exact classical spectrum of the $p$-adic
oscillator whenever its Gaussian conjugation is admissible. For
$\lambda_c,d\in\Cp^\times$ choose $c\in\Cp^\times$ with $c^2=d/\lambda_c$ and
set
\begin{equation}\label{eq:osc-params}
\begin{aligned}
G&=\lambda_c\partial_x^2-dx^2,\qquad \omega=\lambda_c c,\\
q&=|c|_p R^2,\qquad u=q^2=|d/\lambda_c|_p R^4,\qquad v=-\log_p q.
\end{aligned}
\end{equation}
The weak-potential (admissible) regime is $q<r_p$, equivalently $u<r_p^2$ or
$v>b_p$. Define a continuous strictly increasing function
$W:\mathbb R\to(-\infty,b_p)$ by
\begin{equation}\label{eq:W-intro}
W(t)=\begin{cases}
t, & t\le 0,\\[2pt]
\displaystyle\sum_{r=1}^{m}p^{-r}+\theta p^{-(m+1)}, &
t=m+\theta\ge0,\quad m\in\NN,\ 0\le\theta<1,
\end{cases}
\end{equation}
with $W(+\infty):=b_p$. Throughout the admissible range $v>b_p$, one has
$2b_p-v<b_p$, so
\begin{equation}\label{eq:critical-intro}
t_*:=W^{-1}(2b_p-v)\in\mathbb R,\qquad \Delta:=|\omega|_p p^{-t_*}
\end{equation}
are well defined and independent of the choice of square root $c$.

\begin{mainthm}[Arithmetic spectral bands of the oscillator]
\label{thmB}
Let $p$ be odd and $u<r_p^2$ (equivalently $q<r_p$). Then the operator
$G=\lambda_c\partial_x^2-dx^2$ on $T_R$ satisfies
\begin{align*}
\sigma(G)=\sigma_{ap}(G)&=\{z\in\Cp:\dist(z,\omega\Zp)\le\Delta\},\\
\sigma_p(G)&=\{z\in\Cp:\dist(z,\omega\Zp)<\Delta\}.
\end{align*}
Every eigenvalue has a two-dimensional eigenspace. If
$\dist(z,\omega\Zp)=\Delta$, then $G-zI$ is injective, has dense nonclosed
range and admits approximate null vectors. Outside the closed tube, $G-zI$
has a bounded two-sided inverse. Moreover,
\[
\rho(G)=\lim_{n\to\infty}\norm{G^n}^{1/n}=\sup_{z\in\sigma(G)}|z|_p
=\max\{|\lambda_c|_p r_p^2 R^{-2},\ |\omega|_p\}.
\]
If $d(z):=\dist(z,\sigma(G))$, then, as $d(z)\downarrow\Delta$ through resolvent points,
\[
 \norm{(G-zI)^{-1}}\asymp_{p,t_*}(d(z)-\Delta)^{-1}.
\]
Consequently there are three geometric regimes (Theorem~\ref{thm:osc},
Proposition~\ref{prop:bands}):
\begin{enumerate}
\item[(1)] for $u<r_p^4$ ($t_*<0$), $\sigma(G)=D_{\Delta}$ and
$\sigma_p(G)=D^-_{\Delta}$ are concentric discs of radius
$\Delta=|\lambda_c|_p r_p^2 R^{-2}$;
\item[(2)] at $u=r_p^4$ ($t_*=0$), $\sigma(G)=D_{|\omega|_p}$ is still a closed
disc, but $\sigma_p(G)=\bigsqcup_{j=0}^{p-1}\{z:|z-\omega j|_p<|\omega|_p\}$.
The outer sphere contains both eigenvalues and non-eigenvalues;
\item[(3)] for $r_p^4<u<r_p^2$ ($t_*>0$), $\sigma(G)$ splits into
$p^{\lceil t_*\rceil}$ disjoint closed discs of radius $\Delta<|\omega|_p$ and
$\sigma_p(G)$ into $p^{\lfloor t_*\rfloor+1}$ disjoint open discs, with
successive splitting thresholds $u_m=r_p^{2(1+p^{-m})}\uparrow r_p^2$, while
$\rho(G)=|\omega|_p=|\lambda_c d|_p^{1/2}$.
\end{enumerate}
\end{mainthm}

The normalized spectra $\omega^{-1}\sigma(G)$ converge in Hausdorff distance
to $\Zp$ as $u\uparrow r_p^2$. Only the first threshold changes the formula
for $\rho(G)$: the two terms in the maximum agree at $u=r_p^4$.
The finer splittings are invisible to this radius. They remain visible,
however, in every nontrivial norm-convergent exponential of the oscillator:
the scalar exponential transports the discs and their spectral types and
rescales distances by the absolute value of time
(Proposition~\ref{prop:evolution}).

The third result extends the same arithmetic mechanism to operators of higher order. For $m\ge1$ prime to $p$, an offset $A\in\Zp$ and a unit $B\in\Zp^\times$, the operator $H=\partial_x^m+c(AI+BN_0)$ has the same spectral geometry; the $m$ residue classes modulo $m$ replace the two parities, and every eigenvalue has an $m$-dimensional eigenspace.

\begin{mainthm}[Higher-order affine Euler operators]
\label{thmC}
Let $m\ge1$, $p\nmid m$, $A\in\Zp$, $B\in\Zp^\times$ and $c\in\Cp^\times$. Put $q_m=|c|_pR^m$ and assume $q_m<r_p^{m-1}$. Set
\[
 \upsilon_m=-\log_p q_m,\qquad \tau=W^{-1}(mb_p-\upsilon_m),\qquad
 \Delta_m=|c|_p p^{-\tau}.
\]
Then
\[
\begin{aligned}
 \sigma(H)=\sigma_{ap}(H)&=\{\mu\in\Cp:\dist(\mu,c\Zp)\le\Delta_m\},\\
 \sigma_p(H)&=\{\mu\in\Cp:\dist(\mu,c\Zp)<\Delta_m\}.
\end{aligned}
\]
Every eigenvalue has an $m$-dimensional eigenspace. At equality in this
distance inequality, the operator $H-\mu I$ is injective with dense
nonclosed range; outside the closed tube it has a bounded two-sided inverse.
Moreover,
\[
 \rho(H)=\lim_{n\to\infty}\norm{H^n}^{1/n}
 =\sup_{\mu\in\sigma(H)}|\mu|_p
 =\max\{|c|_p,\ r_p^mR^{-m}\}.
\]
After Gaussian conjugation and scaling, the oscillator of Theorem~\ref{thmB} is the case $m=2$, $A=1$, $B=2$.
\end{mainthm}

The proof, together with a reformulation in terms of $\mu=c\eta$, is Theorem~\ref{thm:affine}.

The fourth result is the operator-theoretic obstruction to reconstruction by
bounded generators on $T_R$. Let $T_{R,R}=T_R\hat\otimes T_R$ be the bidisc
Tate algebra of globally analytic bivariate kernels on $D_R\times D_R$, and
denote by $\calC(T_R)\subset L(T_R)$ the ideal of completely continuous
operators, defined as the operator-norm closure of finite-rank operators.

\begin{mainthm}[Obstruction to reconstruction by bounded generators]
\label{thmD}
Let $\mathcal K\in T_{R,R}$ be a global analytic bivariate kernel and
$\psi\in T_R^\vee$. Then $(T_\psi f)(x):=\psi_y(\mathcal K(x,y)f(y))$ defines a
completely continuous operator $T_\psi\in\calC(T_R)$ with
$\norm{T_\psi}\le\norm{\mathcal K}_{R,R}\norm{\psi}$ (Proposition~\ref{prop:Tpsi},
Theorem~\ref{thm:cc}). Its spectrum is at most countable with the only possible
accumulation point $0$, and its Fredholm determinant $\det(I-zT_\psi)$ is
entire. On the infinite-dimensional space $T_R$, $T_\psi$ has no bounded
two-sided inverse; in particular, $T_\psi$ is neither a norm-convergent
exponential $\exp(tG)$ of a bounded generator $G\in L(T_R)$ nor a member of any
group of bounded invertible operators on $T_R$ (Theorem~\ref{thm:nogo}).
\end{mainthm}

For the free Gaussian kernel $U^{\mathrm{free}}(y,x)=e_p(A(y-x)^2)$, membership
in $T_{R,R}$ is equivalent to $|A|_pR^2<r_p$. Quantitatively, with
$A=1/(2\tau)$, the kernel series converges in $T_{R,R}$ precisely for
$|\tau|_p>R^2/r_p$, whereas the operator series
$\exp(\frac{\tau}{2}\partial_x^2)$ converges in $L(T_R)$ precisely for
$|\tau|_p<R^2/r_p$ (for odd $p$); neither converges at equality
(Lemma~\ref{lem:complement}).

The fifth result distinguishes operator-norm convergence at $|h|_p<R$
from convergence on each vector at $|h|_p=R$. For a bounded measure $\nu$ on $\Zp$ let
$A_\nu(T)=\int_{\Zp}(1+T)^y\,d\nu(y)$ be its Amice transform and
$L_\nu(\xi)=\int_{\Zp}e_p(\xi y)\,d\nu(y)$ its local Laplace transform, and let
$K\cong 1+T\OO[[T]]$ be the convolution group of normalized bounded measures on
$\Zp$ of norm at most one (Proposition~\ref{prop:K}). For $|h|_p\le R$ put
\[
 (\Theta_h^\nu f)(x)=\int_{\Zp} f(x-hy)\,d\nu(y).
\]
Write $\calD_R$ for the algebra of series $\sum_k c_k\partial^{[k]}$
with $|c_k|_p R^{-k}\to0$. We use $T_R\langle\alpha\rangle$ for power
series in $\alpha$ whose coefficients tend to zero in $T_R$.

The next theorem separates the norm-convergent operator calculus for
$|h|_p<R$ from the orbitwise action at the critical radius, and identifies
through the first moment when a single operator-norm expansion survives at
the endpoint.

\begin{mainthm}[Overconvergent spectral calculus and rigid-analytic flow]
\label{thmE}
Let $T_c=\sum_{k\ge0}c_k\partial^{[k]}\in\calD_R$ have an overconvergent
Borel--Laplace symbol $\Phi(T_c)(\xi)=\sum_{k\ge0}(c_k/k!)\xi^k\in T_s$ for some
$s>r_p/R$. Then (Theorem~\ref{thm:spectralmap})
\[
\begin{gathered}
\sigma(T_c)=\sigma_{ap}(T_c)=\Phi(T_c)(D_{r_p/R}),\qquad
\sigma_p(T_c)=\Phi(T_c)(D^-_{r_p/R}),\\
\rho(T_c)=\norm{\Phi(T_c)}_{T_{r_p/R}}.
\end{gathered}
\]
Consequently, for $\nu\in K$ and $|h|_p<R$,
the convolution operator $\Theta_h^\nu$ lies in $\calD_R^\times$,
$\mathcal A_{\nu,h}:=\operatorname{Log}_p\Theta_h^\nu$ converges in $\calD_R$
with $\rho(\mathcal A_{\nu,h})\le(|h|_p/R)r_p<r_p$,
\[
\sigma(\Theta_h^\nu)=L_\nu(-hD_{r_p/R}),\qquad
\sigma(\mathcal A_{\nu,h})=\operatorname{Log}_p L_\nu(-hD_{r_p/R}),
\]
and $\Theta_h^{\nu^{*\alpha}}=\exp(\alpha\mathcal A_{\nu,h})$ in $\calD_R$ for
all $\alpha\in\OO$ (Corollary~\ref{cor:strict}). For $|h|_p\le R$, writing
$m_1=\int_{\Zp}y\,d\nu(y)$, the operator-valued map
$\alpha\mapsto\Theta_h^{\nu^{*\alpha}}$ belongs to $L(T_R)\langle\alpha\rangle$
if and only if $|h|_p|m_1|_p<R$, in which case it equals the operator-norm
exponential $\exp(\alpha A_{\nu,h})$ throughout $\OO$
(Theorem~\ref{thm:endpoint}).

Moreover, let $\nu\in K$, $h\in\Cp$ with $|h|_p\le R$,
$a\in\Cp^\times$, $B_a=\{V\in T_R:\norm{aV}_R<r_p\}$ and
$F:=e_p(-aV)$ for $V\in B_a$. For $k\ge1$, the interpolated moments
$m_k(\nu^{*\alpha})$ lie in $\alpha\,\OO[\alpha]$, while $m_0=1$
(Lemma~\ref{lem:moments}). For each $f\in T_R$ and $V\in B_a$, the maps
\[
\alpha\longmapsto\Theta_h^{\nu^{*\alpha}}f,\qquad
\alpha\longmapsto D_{\nu^{*\alpha}}V
:=-a^{-1}\operatorname{Log}_p\big(\Theta_h^{\nu^{*\alpha}}F\big)
\]
extend from $\Zp$ to globally rigid-analytic orbits in $T_R\langle\alpha\rangle$,
defining isometric group actions of $(\OO,+)$ on $T_R$ and on $B_a$
(Theorem~\ref{thm:flow}). The generating vector field is
\[
\begin{gathered}
\beta_\nu V=-a^{-1}F^{-1}\sum_{k\ge1}(-h)^k\kappa_k(\nu)\,\partial^{[k]}F,\\
\kappa_k(\nu)=\sum_{j=1}^k S(k,j)\,j!\,[T^j]\log A_\nu(T)\in\OO,
\end{gathered}
\]
with $\norm{D_{\nu^{*\alpha}}V-V-\alpha \beta_\nu V}_R\le\norm{V}_R|\alpha|_p^2$
for all $\alpha\in\OO$. Here $S(k,j)$ denotes a Stirling number of the
second kind.
\end{mainthm}

The constant and exponent in the quadratic remainder bound are optimal
uniformly over the stated class.

Here $\nu^{*\alpha}$ for $\alpha\notin\Zp$ denotes moment interpolation;
no representing measure is required. At $|h|_p=R$, every orbit remains in
$T_R\langle\alpha\rangle$; the operator-valued map has a single restricted
operator-norm expansion precisely when the first-moment condition above
holds, and otherwise it is only locally analytic in operator norm
(Theorem~\ref{thm:endpoint} and Remark~\ref{rem:boundary}).

The Cole--Hopf change of variables linearizes the action on weights. On
potentials the obstruction to linearity involves all higher cumulants,
not just the second (Example~\ref{ex:zerocumulant}). We write
$D_{\nu}=D_{\nu^{*1}}$ for the step at $\alpha=1$.

The sixth result is the following criterion, which distinguishes linearity
of the action, linearity of its generator, and the vanishing of all higher
cumulants.

\begin{mainthm}[Dirac criterion for linearity of the potential flow]
\label{thmF}
Let $\nu\in K$, $a\in\Cp^\times$, $0<|h|_p\le R$, and let
$B_a$ be as in Theorem~\ref{thmE}. A map on $B_a$ is called linear if it is
the restriction of a bounded $\Cp$-linear map on $T_R$. The following are
equivalent (Theorem~\ref{thm:dirac}):
\begin{enumerate}
\item[(1)] $D_{\nu}$ is linear on $B_a$;
\item[(2)] $\Theta_h^\nu$ is a unital algebra homomorphism on $T_R$;
\item[(3)] $\nu=\delta_y$ for some $y\in\Zp$;
\item[(4)] $D_{\nu^{*\alpha}}V(x)=V(x-\alpha hy)$ for some $y\in\Zp$
and all $V\in B_a$, $\alpha\in\OO$;
\item[(5)] the generating vector field $\beta_\nu$ is linear on $B_a$;
\item[(6)] $\kappa_k(\nu)=0$ for every $k\ge2$.
\end{enumerate}
Furthermore, a single bounded linear operator $\mathcal B\in L(T_R)$ satisfying
$D_{\nu^{*\alpha}}=\exp(\alpha\mathcal B)$ on $B_a$, with operator-norm
convergence for every $\alpha\in\OO$, exists if and only if $\nu=\delta_y$ with
$|hy|_p<R$; in that case $\mathcal B=-hy\partial_x$. In particular, for the
symmetric step $\nu=\frac12(\delta_1+\delta_{-1})$ and $h\ne0$, the potential
flow is nonlinear and admits no bounded linear generator $\mathcal B$.
\end{mainthm}

Section~\ref{sec:prelim} develops the analytic and arithmetic tools.
Section~\ref{sec:canonical} proves Theorem~\ref{thmA}, and
Section~\ref{sec:osc} proves Theorems~\ref{thmB} and~\ref{thmC}.
Section~\ref{sec:kernels} treats kernel operators and proves
Theorem~\ref{thmD}; Section~\ref{sec:flow} proves
Theorems~\ref{thmE} and~\ref{thmF}.
Section~\ref{sec:disc} discusses the scope of the results and open questions.
Appendix~\ref{app:check} gives quantitative
resolvent bounds, Appendix~\ref{app:dict} compares normalizations, and
Appendix~\ref{app:proof} lists external inputs.

\section{Preliminaries}
\label{sec:prelim}

Two radii enter the analysis. The scalar exponential has convergence radius
$r_p$, whereas the convergence of an operator exponential also depends on the
power growth of its generator. We record the scalar estimates and their
Banach-algebra versions, and then relate divided derivatives to convolution.

\subsection{The Tate algebra, $e_p$, $\operatorname{Log}_p$ and $r_p$}

\begin{lem}\label{lem:legendre}
For $n\ge0$, with $s_p(n)$ denoting the sum of the base-$p$ digits of $n$ and
$b_p=1/(p-1)$,
\[
v_p(n!)=\sum_{j\ge1}\lfloor n/p^j\rfloor=b_p\big(n-s_p(n)\big),\qquad
|n!|_p=r_p^n p^{b_p s_p(n)},
\]
\[
\lim_{n\to\infty}|n!|_p^{1/n}=p^{-b_p}=:r_p.
\]
\end{lem}

\begin{proof}
Counting multiples of $p^j$ gives $v_p(n!)=\sum_{j\ge1}\lfloor n/p^j\rfloor$,
and expanding $n$ in base $p$ gives
$(p-1)\sum_{j\ge1}\lfloor n/p^j\rfloor=n-s_p(n)$. Dividing by $n$ yields
$\log_p|n!|_p^{1/n}=-b_p+b_p s_p(n)/n$, and
$0\le s_p(n)/n\le (p-1)(\log_p(n+1)+1)/n\to0$.
\end{proof}

Write $E_p:=\{z\in\Cp:|z|_p<r_p\}$ and, in a Banach algebra $\mathcal A$,
write $B_{\mathcal A}(a,s):=\{v\in\mathcal A:\norm{v-a}<s\}$. We distinguish
the convergence domain of the logarithm from the smaller ball on which it
inverts the exponential (see also \cite{Robert}).

\begin{lem}\label{lem:ep}
Let $\mathcal A$ be a unital commutative non-Archimedean Banach algebra over
$\Cp$ with $\norm{1}=1$.
\begin{enumerate}
\item[(i)] The series $e_p(u)=\sum_{n\ge0}u^n/n!$ converges on
$B_{\mathcal A}(0,r_p)$. If $\norm{u}=r_p$ and $\norm{u^n}=\norm{u}^n$ for
every $n\ge1$, it diverges.
The series $\operatorname{Log}_p(1+w)=\sum_{n\ge1}(-1)^{n+1}w^n/n$ converges on
$B_{\mathcal A}(1,1)$.
\item[(ii)] $e_p:B_{\mathcal A}(0,r_p)\to B_{\mathcal A}(1,r_p)$ and
$\operatorname{Log}_p:B_{\mathcal A}(1,r_p)\to B_{\mathcal A}(0,r_p)$ are
mutually inverse bijections; they are group homomorphisms between
$(B_{\mathcal A}(0,r_p),+)$ and $(B_{\mathcal A}(1,r_p),\times)$, with
$e_p(u)^{-1}=e_p(-u)$.
\item[(iii)] The maps are isometries:
\[
\begin{aligned}
\norm{e_p(u)-e_p(u')}&=\norm{u-u'}
 &&(u,u'\in B_{\mathcal A}(0,r_p)),\\
\norm{\operatorname{Log}_p(v)-\operatorname{Log}_p(v')}&=\norm{v-v'}
 &&(v,v'\in B_{\mathcal A}(1,r_p)).
\end{aligned}
\]
In particular, for $\norm{u},\norm{w}<r_p$,
$\norm{e_p(u)-1}=\norm{u}$ and $\norm{\operatorname{Log}_p(1+w)}=\norm{w}$, so
$\norm{e_p(u)}=1$ and $\norm{1+w}=1$ on these balls.
\end{enumerate}
\end{lem}

\begin{proof}
(i) For $n\ge1$, Lemma~\ref{lem:legendre} and $s_p(n)\ge1$ give
\[
 |1/n|_p\le |1/n!|_p
 =r_p^{1-n}p^{-b_p(s_p(n)-1)}\le r_p^{1-n}.
\]
Thus $\norm{u^n/n!}\le\norm{u}(\norm{u}/r_p)^{n-1}$, which tends to zero
if $\norm{u}<r_p$. Under the boundary hypotheses the term with $n=p^j$ has
norm $r_p^{p^j}/|(p^j)!|_p=r_p$. For $\norm{w}<1$, the separate estimate
$\norm{w^n/n}\le n\norm{w}^n\to0$ proves convergence of the logarithm.

(ii)--(iii) On every closed disc of radius $0<s<r_p$ about zero, both
$e_p(X)-1$ and $\operatorname{Log}_p(1+X)$ have Gauss norm $s$:
the linear coefficient is $1$ and every term of degree $n\ge2$ has norm
at most $s(s/r_p)^{n-1}$. Hence their compositions converge in the algebra
of restricted series of radius $s$ and agree coefficientwise with the
formal compositions, both equal to $X$. Evaluation at elements of norm at
most $s$ gives the inverse identities. The Cauchy product and commutativity
give $e_p(u+u')=e_p(u)e_p(u')$ on the open $r_p$-ball, so its inverse map
is also a group homomorphism.

The same linear-term estimate gives $\norm{e_p(u)-1}=\norm{u}$ and
$\norm{e_p(\pm u)}=1$. Multiplication by $e_p(u')$ is an isometry since it
and its inverse are contractions. Applying this to
$e_p(u)-e_p(u')=e_p(u')\big(e_p(u-u')-1\big)$ proves the two-point
isometry for the exponential, and hence for its inverse on
$B_{\mathcal A}(1,r_p)$.
\end{proof}

The logarithm is not isometric on its full convergence ball even over $\Cp$.
Indeed, for a primitive $p$-th root of unity $\zeta$ one has
$|\zeta-1|_p=r_p$: all $|1-\zeta^i|_p$ for $1\le i<p$ are equal by the
geometric sum formula in both directions, and $\prod_{i=1}^{p-1}(1-\zeta^i)=p$.
The formal identity $\operatorname{Log}_p((1+X)^p)=p\operatorname{Log}_p(1+X)$
converges on every closed disc of radius $s<1$, since $(1+X)^p-1$ has
Gauss norm at most $s$ there. Thus $\operatorname{Log}_p(\zeta)=0$.

\subsection{Units of $T_R$ and the Gaussian conjugation}

For $0\ne f=\sum_n a_nx^n\in T_R$, let $i(f)$ be the largest index at which
$|a_n|_pR^n$ attains its maximum. In the coefficient of degree $i(f)+i(g)$
of $fg$, the product of the two selected coefficients strictly dominates
all other summands; no larger degree attains the same weighted norm. Thus
$\norm{fg}_R=\norm{f}_R\norm{g}_R$ and $i(fg)=i(f)+i(g)$ for nonzero $f,g$.
A unit must therefore have $i(f)=0$, and conversely the geometric series
gives an inverse in this case. Equivalently,
$T_R^\times=\Cp^\times\bigl(1+\{h\in T_R:\norm{h}_R<1\}\bigr)$.

\begin{lem}[Gaussian unit criterion]\label{lem:gauss}
Let $b\in\Cp$. Then $e_p(bx^2)\in T_R$ if and only if $|b|_pR^2<r_p$. In that
case $e_p(bx^2)\in T_R^\times$ with $\norm{e_p(bx^2)}_R=\norm{e_p(-bx^2)}_R=1$
and inverse $e_p(-bx^2)$.
\end{lem}

\begin{proof}
Put $q_0:=|b|_pR^2=\norm{bx^2}_R$. The $n$-th term of $e_p(bx^2)$ has Gauss
norm $q_0^n|n!|_p^{-1}=(q_0/r_p)^n p^{-b_p s_p(n)}$, which tends to $0$ if and
only if $q_0<r_p$ (at $q_0=r_p$, the terms at $n=p^j$ equal $r_p$). When
$q_0<r_p$, Lemma~\ref{lem:ep} applied in $\mathcal A=T_R$ gives
$e_p(bx^2)\in T_R^\times$ with inverse $e_p(-bx^2)$ and norms equal to $1$.
\end{proof}

With $b=c/2$ and $c^2=d/\lambda_c$ (for odd $p$, $|2|_p=1$), the admissibility
condition $|b|_pR^2<r_p$ reads $q=|c|_pR^2<r_p$, equivalently
$u=|d/\lambda_c|_pR^4<r_p^2$.

\subsection{The divided-derivative algebra $\calD_R$}

We reserve $D_R$ for the closed disc and $\calD_R$ for the operator algebra.
Write $\partial^{[k]}:=\partial_x^k/k!$, so that
$\partial^{[k]}(x^n)=\binom nk x^{n-k}$ (zero for $n<k$) and
$\partial^{[k]}e_p(\lambda x)=\frac{\lambda^k}{k!}e_p(\lambda x)$ as a formal
identity. Define
\[
\calD_R:=\Big\{T_c=\sum_{k\ge0}c_k\partial^{[k]}:\ c_k\in\Cp,\
|c_k|_pR^{-k}\to0\Big\}\ \subset L(T_R).
\]
It is essential that the series defining elements of $\calD_R$ converge in
operator norm.

\begin{lem}\label{lem:deriv}
For $k\ge0$, $\norm{\partial^{[k]}}_{L(T_R)}=R^{-k}$ and
$\norm{\partial_x^k}_{L(T_R)}=|k!|_pR^{-k}$. Hence $\partial_x$ is bounded with
$\norm{\partial_x}=R^{-1}$ and power-growth radius
$\rho(\partial_x)=\lim_k|k!|_p^{1/k}R^{-1}=r_p/R$.
\end{lem}

\begin{proof}
For $f=\sum a_nx^n$, $\partial^{[k]}f=\sum_{n\ge k}a_n\binom nkx^{n-k}$, so
$\norm{\partial^{[k]}f}_R\le\max_n|a_n|_pR^nR^{-k}=R^{-k}\norm{f}_R$ since
$|\binom nk|_p\le1$; equality holds for $f=x^k$. Then
$\partial_x^k=k!\partial^{[k]}$, and Lemma~\ref{lem:legendre} gives
$\rho(\partial_x)=r_p/R$.
\end{proof}

\begin{lem}\label{lem:calD}
$\calD_R$ is a closed commutative unital $\Cp$-subalgebra of $L(T_R)$, and for
$T_c\in\calD_R$,
\[
\norm{T_c}_{L(T_R)}=\max_{k\ge0}|c_k|_pR^{-k}.
\]
\end{lem}

\begin{proof}
Lemma~\ref{lem:deriv} gives $\norm{T_c}\le\max_k|c_k|_pR^{-k}$. Conversely,
the constant term of $T_c(x^k)$ is $c_k$, so
$\norm{T_c(x^k)}_R\ge|c_k|_p=|c_k|_pR^{-k}\norm{x^k}_R$ for every $k$.
This identifies $\calD_R$ isometrically with the complete space of weighted
null sequences. Finite sums form a commutative unital algebra by
$\partial^{[k]}\circ\partial^{[\ell]}=\binom{k+\ell}{k}\partial^{[k+\ell]}$;
the same holds for their norm closure.
\end{proof}

\subsection{The Borel--Laplace symbol $\Phi$: contractive, not isometric}

Set $s_0:=r_p/R$. The symbol of $T_c\in\calD_R$ is
$\Phi(T_c)(\xi)=\sum_{k\ge0}(c_k/k!)\xi^k$.

\begin{lem}\label{lem:phi}
For $T_c\in\calD_R$ define $\Phi(T_c)(\xi):=\sum_{k\ge0}\frac{c_k}{k!}\xi^k$.
Then:
\begin{enumerate}
\item[(1)] $\Phi:\calD_R\to T_{s_0}$ is an injective $\Cp$-algebra homomorphism
(composition becomes multiplication of symbols).
\item[(2)] $\Phi$ is \textbf{contractive}:
$\norm{\Phi(T_c)}_{T_{s_0}}\le\norm{T_c}_{L(T_R)}$.
\item[(3)] $\Phi$ is \textbf{not isometric}:
$\norm{\Phi(\partial_x)}_{T_{s_0}}=r_p/R\ne R^{-1}=\norm{\partial_x}$. More
precisely,
\[
\norm{\Phi(T_c)}_{T_{s_0}}
=\max_{k\ge0}|c_k|_pR^{-k}\,p^{-b_p s_p(k)}.
\]
\item[(4)] $\Phi$ is isometric for the weighted norm
$\norm{S}^\star:=\max_k|[\xi^k]S|_p\,|k!|_pR^{-k}$ on its image:
$\norm{\Phi(T_c)}^\star=\norm{T_c}$.
\item[(5)] On exponentials,
$T_ce_p(\lambda x)=\Phi(T_c)(\lambda)\,e_p(\lambda x)$ whenever
$|\lambda|_p<s_0$.
\end{enumerate}
\end{lem}

\begin{proof}
(1)--(3) By Lemma~\ref{lem:legendre},
\[
|c_k/k!|_p s_0^k=|c_k|_pR^{-k}\,\frac{r_p^k}{|k!|_p}
=|c_k|_pR^{-k}\,p^{-b_p s_p(k)}\le|c_k|_pR^{-k}\to0.
\]
Thus $\Phi(T_c)\in T_{s_0}$, $\Phi$ is injective and
contractive, and the exact norm formula follows. Multiplicativity follows from
$\frac{c_k}{k!}\frac{d_\ell}{\ell!}=\frac{c_kd_\ell}{(k+\ell)!}\binom{k+\ell}{k}$
and $\partial^{[k]}\partial^{[\ell]}=\binom{k+\ell}{k}\partial^{[k+\ell]}$.
For $T_c=\partial_x$ ($c_1=1$, $s_p(1)=1$), $\norm{\Phi(\partial_x)}_{T_{s_0}}=r_p/R<R^{-1}$.
(4) $[\xi^k]\Phi(T_c)=c_k/k!$, so
$|[\xi^k]\Phi(T_c)|_p|k!|_pR^{-k}=|c_k|_pR^{-k}$.
(5) $\partial^{[k]}e_p(\lambda x)=(\lambda^k/k!)e_p(\lambda x)$, and summing
over $k$ converges in $T_R$.
\end{proof}

The defect factor $p^{-b_p s_p(k)}\le1$ equals $1$ only at $k=0$, and takes its
largest nontrivial value $r_p=p^{-b_p}$ along powers $k=p^j$ ($j\ge0$).
The spectral mapping theorem in Section~\ref{sec:flow} uses contractivity
and injectivity, together with a lifting argument for overconvergent symbols.

\subsection{The Amice--Laplace dictionary and the group $K$}

Let $K$ consist of all bounded $\Cp$-linear functionals (measures) $\nu$ on
$C(\Zp,\Cp)$ with $\nu(1)=1$ and $\norm{\nu}\le1$. We write
$\int_{\Zp}f(y)\,d\nu(y)$ for $\nu(f)$; positivity is not assumed. Define
the Amice and local Laplace transforms
\[
\begin{gathered}
A_\nu(T)=\int_{\Zp}(1+T)^y\,d\nu(y)
=\sum_{n\ge0}\left(\int_{\Zp}\binom{y}{n}\,d\nu(y)\right)T^n,\\
L_\nu(\xi):=\int_{\Zp}e_p(\xi y)\,d\nu(y)
\end{gathered}
\]
for $|\xi|_p<r_p$, with the Amice series viewed formally or evaluated at
$|T|_p<1$. By Mahler's expansion \cite{Mahler} and Amice's theorem \cite{Amice},
bounded coefficient sequences pair with null Mahler coefficients,
and convolution of measures becomes multiplication of Amice transforms by the
binomial identity $\binom{y+y'}{n}=\sum_{i+j=n}\binom{y}{i}\binom{y'}{j}$.

\begin{prop}[The kernel group]\label{prop:K}
The Amice transform is a group isomorphism from $K$ under convolution to
the multiplicative group of integral series with constant term $1$:
\[
K\cong 1+T\OO[[T]]
=\Big\{1+\sum_{n\ge1}a_nT^n:\ a_n\in\OO\Big\}.
\]
In particular, $\nu^{*\alpha}$ is defined in $K$ for every $\alpha\in\Zp$ by
$A_{\nu^{*\alpha}}(T)=A_\nu(T)^\alpha$.
\end{prop}

\begin{proof}
If $\norm{\nu}\le1$ and $\nu(1)=1$, then
$|[T^n]A_\nu|_p=|\langle\nu,\binom{\cdot}{n}\rangle|_p\le1$ and
$[T^0]A_\nu=1$, so $A_\nu\in1+T\OO[[T]]$. Conversely, given
$1+\sum_{n\ge1}a_nT^n$ with $a_n\in\OO$, put $a_0=1$ and write
$(\nabla f)(y)=f(y+1)-f(y)$. Mahler's theorem defines a unique bounded
functional $\nu$ on $C(\Zp,\Cp)$ by
$\langle\nu,f\rangle=\sum_{n\ge0}a_n\nabla^n f(0)$, satisfying
$\norm{\nu}=\sup_n|a_n|_p\le1$ and $\nu(1)=1$. Multiplicativity
$A_{\nu*\nu'}=A_\nu A_{\nu'}$ and the formal inverse
$(1+B)^{-1}=\sum_{i\ge0}(-B)^i$ for $B\in T\OO[[T]]$ give the group
isomorphism. For $\alpha\in\Zp$, $\binom{\alpha}{i}\in\Zp$ for all $i\ge0$,
so $(1+B)^\alpha\in 1+T\OO[[T]]$.
\end{proof}

\begin{ex}\label{ex:delta1}
For $\nu=\delta_1$ one has $A_{\delta_1}(T)=1+T$, whose $T$-coefficient is $1$,
a unit of $\OO$ not in the maximal ideal $\mathfrak m=\{z\in\Cp:|z|_p<1\}$.
Thus the image of $K$ is not confined to $1+T\mathfrak m[[T]]$;
the nonconstant coefficients of $A_\nu$ are arbitrary elements
of $\OO$. For $\alpha\in\OO\setminus\Zp$, $(1+T)^\alpha$ need not lie in
$1+T\OO[[T]]$ (e.g.\ if $\bar\alpha\notin\mathbb F_p$, then
$|\binom{\alpha}{p}|_p=p>1$); Section~\ref{sec:flow} therefore interpolates
moments rather than measures.
\end{ex}

\begin{lem}[Convolution operators $\Theta_h^\nu$ and Laplace--Amice formula]
\label{lem:laplace}
Let $\nu\in K$ and $h\in\Cp$ satisfy $|h|_p\le R$. Define
$\Theta_h^\nu\in L(T_R)$ by
\[
(\Theta_h^\nu f)(x):=\int_{\Zp}f(x-hy)\,d\nu(y).
\]
Write $m_k(\nu):=\int_{\Zp}y^k\,d\nu(y)\in\OO$ for the $k$-th moment of $\nu$.
Then:
\begin{enumerate}
\item[(1)] For every $f\in T_R$ and $|h|_p\le R$, the Taylor series
$\Theta_h^\nu f=\sum_{k\ge0}(-h)^k m_k(\nu)\,\partial^{[k]}f$ converges in
$T_R$, and $\norm{\Theta_h^\nu}_{L(T_R)}\le1$.
\item[(2)] When $|h|_p<R$, the series
$\Theta_h^\nu=\sum_{k\ge0}(-h)^k m_k(\nu)\,\partial^{[k]}$ converges in operator
norm, so $\Theta_h^\nu\in\calD_R$; its symbol
$\Phi(\Theta_h^\nu)(\xi)=L_\nu(-h\xi)=A_\nu\big(e_p(-h\xi)-1\big)$ converges
on every closed disc $D_s$ with $|h|_p s<r_p$ (hence is overconvergent over
$D_{r_p/R}$).
\item[(3)] For all $|h|_p\le R$ and $|\lambda|_p R<r_p$,
$\Theta_h^\nu e_p(\lambda x)=L_\nu(-h\lambda)\,e_p(\lambda x)$.
\item[(4)] For all $|h|_p\le R$, $\Theta_h^{\nu*\nu'}=\Theta_h^\nu\circ\Theta_h^{\nu'}$
and $\Theta_h^{\delta_0}=I$; thus $\nu\mapsto\Theta_h^\nu$ is a group
homomorphism $K\to GL(T_R)$ (and into $\calD_R^\times$ when $|h|_p<R$).
\end{enumerate}
\end{lem}

\begin{proof}
For $h=0$ all assertions follow from $\Theta_0^\nu=I$. Suppose $h\ne0$.
(1) On a monomial $x^n$,
\[
\Theta_h^\nu(x^n)=\int_{\Zp}(x-hy)^n\,d\nu(y)
=\sum_{k=0}^n(-h)^k m_k(\nu)\binom{n}{k}x^{n-k}.
\]
For $f=\sum_{n\ge0}a_nx^n\in T_R$, we have
$R^k\norm{\partial^{[k]}f}_R\le\sup_{n\ge k}|a_n|_p R^n\to0$ and
$|m_k(\nu)|_p\le\norm{\nu}\le1$, so the series
$\sum_{k\ge0}(-h)^k m_k(\nu)\,\partial^{[k]}f$ converges in $T_R$ with norm at
most $\norm{f}_R$. For fixed $x\in D_R$, the polynomial truncations of $f$
converge uniformly at $x-hy$ for $y\in\Zp$, since $|x-hy|_p\le R$.
Applying $\nu$ gives the asserted integral representation.

(2) When $|h|_p<R$, $|(-h)^k m_k(\nu)|_p R^{-k}\le(|h|_p/R)^k\to0$, so
$\Theta_h^\nu\in\calD_R$ and $\norm{\Theta_h^\nu-I}\le|h|_p/R<1$, hence
$\Theta_h^\nu\in\calD_R^\times$. Its symbol is
$\sum_{k\ge0}(-h\xi)^k m_k(\nu)/k!=L_\nu(-h\xi)$. For $|h|_ps<r_p$,
$\norm{e_p(-h\xi)-1}_{T_s}=|h|_ps<1$, so the substitution into $A_\nu$
converges in $T_s$. The identity $(1+(e_p(-h\xi)-1))^y=e_p(-hy\xi)$
holds first for $y\in\NN$ and then by continuity for $y\in\Zp$; the
binomial series converges uniformly in $y$. Integration therefore gives
$L_\nu(-h\xi)=A_\nu(e_p(-h\xi)-1)$. At $|h|_p=R$, the coefficients for
$\nu=\delta_1$ have $|(-h)^k m_k(\delta_1)|_p R^{-k}=1$ for all $k$.
They are uniquely determined by the constant terms of the images of $x^k$,
so $\Theta_h^{\delta_1}\notin\calD_R$ (see Remark~\ref{rem:boundary}).

(3) Since $|\lambda h y|_p\le|\lambda|_p R<r_p$, Lemma~\ref{lem:ep}(ii) yields
$e_p(\lambda(x-hy))=e_p(\lambda x)e_p(-h\lambda y)$, and integrating against
$\nu$ gives the claim.

(4) On monomials, the binomial identity
\[
m_k(\nu*\nu')=\sum_{i+j=k}\binom{k}{i}m_i(\nu)m_j(\nu')
\]
gives
$\Theta_h^{\nu*\nu'}(x^n)=\Theta_h^\nu(\Theta_h^{\nu'}(x^n))$; density of
polynomials extends this to $T_R$, and taking $\nu'=\nu^{-1}\in K$ gives
invertibility in $GL(T_R)$ for all $|h|_p\le R$.
\end{proof}

\subsection{The exact exponential test}

\begin{thm}[Exact exponential convergence test]\label{thm:exp}
Let $\mathcal A$ be a unital non-Archimedean Banach algebra over $\Cp$,
$X\in\mathcal A$, and $t\in\Cp$. The norm series
$\exp(tX):=\sum_{n\ge0}(tX)^n/n!$ converges in $\mathcal A$ if and only if
\[
|t|_p\,\rho(X)<r_p,
\]
where $\rho(X)=\lim_{n\to\infty}\norm{X^n}^{1/n}=\inf_{n\ge1}\norm{X^n}^{1/n}$.
In particular, convergence always fails on the boundary $|t|_p\rho(X)=r_p$
(when $\rho(X)>0$). Whenever $|t|_p\rho(X)<r_p$ and $|s|_p\rho(X)<r_p$, one has
$\exp(tX)\exp(sX)=\exp((t+s)X)$, and $\exp(tX)\in\mathcal A^\times$ with
inverse $\exp(-tX)$.
\end{thm}

\begin{proof}
If $t=0$ the series reduces to $1$; if $\rho(X)=0$, the root limit of the
term norms is zero for every $t$. For $t\ne0$ and $\rho(X)>0$, by
Lemma~\ref{lem:legendre},
\[
\lim_{n\to\infty}\left(\frac{|t|_p^n\norm{X^n}}{|n!|_p}\right)^{1/n}
=\frac{|t|_p\rho(X)}{r_p}.
\]
Thus the terms tend to zero if $|t|_p\rho(X)<r_p$ and are unbounded if
$|t|_p\rho(X)>r_p$. At equality $|t|_p\rho(X)=r_p$, submultiplicativity gives
$\norm{X^n}\ge\rho(X)^n$ for every $n\ge1$, so along $n=p^j$ the term norms
satisfy
\[
\frac{|t|_p^{p^j}\norm{X^{p^j}}}{|(p^j)!|_p}
\ge\frac{r_p^{p^j}}{|(p^j)!|_p}=r_p>0,
\]
so the series diverges. In all cases of convergence, the two sequences of
terms for $t$ and $s$ are bounded and tend to zero. Their pairwise products
thus tend to zero as the sum of the indices tends to infinity, so we may
group by total degree. The binomial formula gives
$\exp(tX)\exp(sX)=\exp((t+s)X)$, and $s=-t$ gives the inverse $\exp(-tX)$.
\end{proof}

\begin{rem}\label{rem:exp}
The norm bound $|t|_p\norm{X}<r_p$ is sufficient (since $\rho(X)\le\norm{X}$)
but not necessary: a nonzero nilpotent operator has $\rho(X)=0$ and finite
polynomial exponential for all $t$, and for $\partial_x$ on $T_R$ we have
$\rho(\partial_x)=r_p/R<R^{-1}=\norm{\partial_x}$. Unlike the Archimedean
complex exponential, the $p$-adic operator exponential never converges on its
critical sphere $|t|_p\rho(X)=r_p$.
\end{rem}

\section{The canonical pair on \texorpdfstring{$T_R$}{T\string_R}}
\label{sec:canonical}

On $T_R$ both generators of the Weyl algebra are bounded. Their spectra are
discs, but the distinction between eigenvalues and approximate eigenvalues
is different for each operator. Their product $M_x\partial_x$ has an
arithmetic spectrum rather than a disc.

\paragraph{Multiplication by $x$.}

\begin{prop}\label{prop:Mx}
On $T_R$: $\norm{M_x}_{L(T_R)}=R$, $\rho(M_x)=R$, $\sigma(M_x)=D_R$, and
$\sigma_p(M_x)=\sigma_{ap}(M_x)=\emptyset$.
\end{prop}

\begin{proof}
$\norm{M_xf}_R=\max_n|a_n|_pR^{n+1}=R\norm{f}_R$, so $\norm{M_x^n}=R^n$ and
$\rho(M_x)=R$. For $|\lambda|_p>R$, the geometric series
$(x-\lambda)^{-1}=-\lambda^{-1}\sum_{n\ge0}(x/\lambda)^n$ converges in $T_R$
with norm $|\lambda|_p^{-1}$ and provides a bounded two-sided inverse of
$M_x-\lambda I$. For $|\lambda|_p\le R$, evaluation at $\lambda$,
$\delta_\lambda(f):=\sum_n a_n\lambda^n$, is a bounded functional on $T_R$ with
$\delta_\lambda\circ(M_x-\lambda I)=0$, so
$(M_x-\lambda I)T_R\subseteq\ker\delta_\lambda\subsetneq T_R$ (as
$\delta_\lambda(1)=1\ne0$) and $M_x-\lambda I$ is not surjective. Finally,
multiplicativity of the Gauss norm gives
$\norm{(M_x-\lambda I)f}_R=\norm{x-\lambda}_R\norm{f}_R=R\norm{f}_R$ for
$|\lambda|_p\le R$, so $M_x-\lambda I$ is bounded below; hence
$\sigma_p(M_x)=\sigma_{ap}(M_x)=\emptyset$.
\end{proof}

Evaluation at $\lambda\in D_R$ gives an eigenvector of the transpose of
$M_x$ on $T_R^\vee$, not of $M_x$ on $T_R$. Thus points of $\sigma(M_x)$
arise from failure of surjectivity, not from approximate eigenvectors.

\paragraph{The derivative.}

\begin{thm}\label{thm:partial}
On $T_R$: $\norm{\partial_x}=R^{-1}$, $\rho(\partial_x)=r_p/R$, and
\[
\sigma(\partial_x)=\sigma_{ap}(\partial_x)=D_{r_p/R},\qquad
\sigma_p(\partial_x)=D^-_{r_p/R}.
\]
In particular, $\sigma(\partial_x)\setminus\sigma_p(\partial_x)
=\{\lambda\in\Cp:|\lambda|_p=r_p/R\}\subseteq\sigma_{ap}(\partial_x)$.
This sphere is empty if $r_p/R\notin|\Cp^\times|$.
\end{thm}

\begin{proof}
By Lemma~\ref{lem:deriv}, $\norm{\partial_x^k}=|k!|_pR^{-k}$ and
$\rho(\partial_x)=r_p/R$, so the Neumann series gives
$\sigma(\partial_x)\subseteq D_{r_p/R}$.

Comparing coefficients in $\partial_xf=\lambda f$ yields
$a_n=a_0\lambda^n/n!$, so the formal eigenfunctions are scalar multiples of
$e_p(\lambda x)$. By Lemma~\ref{lem:legendre} (as in Lemma~\ref{lem:ep}(i)),
$e_p(\lambda x)\in T_R$ if and only if $|\lambda|_p R<r_p$. Hence
$\sigma_p(\partial_x)=D^-_{r_p/R}\subseteq\sigma_{ap}(\partial_x)$.

If $|\lambda|_p=r_p/R$, put $M:=p^L-1$ ($L\ge1$) and
$f_M:=\sum_{n=0}^M\frac{\lambda^n}{n!}x^n\in T_R$. Then
$\norm{f_M}_R=\max_{0\le n\le M}p^{-b_p s_p(n)}=1$ (attained at $n=0$), while
\[
(\partial_x-\lambda I)f_M=-\frac{\lambda^{M+1}}{M!}x^M,\qquad
\norm{(\partial_x-\lambda I)f_M}_R=|\lambda|_p\,p^{-L}\longrightarrow0
\]
since $s_p(M)=L(p-1)$. Thus $\lambda\in\sigma_{ap}(\partial_x)\subseteq\sigma(\partial_x)$.
\end{proof}

\begin{rem}[Why truncation is indispensable]\label{rem:trunc}
In the ultrametric topology, $D^-_{r_p/R}$ is both open and closed inside
$D_{r_p/R}$, so no sequence of eigenvalues converges to a boundary point
$|\lambda|_p=r_p/R$. The exponential truncations $f_{p^L-1}$ supply the
approximate eigenvectors, with residual decaying as $p^{-L}$. The same
mechanism --- with two different $p$-adic digit subsequences --- will govern
the equality layer of the oscillator in Section~\ref{sec:osc}.
\end{rem}

\paragraph{The dilation generator.}

\begin{prop}\label{prop:number}
For $N_0:=x\partial_x\in L(T_R)$: $\norm{N_0}=1$, $\rho(N_0)=1$,
\[
\sigma(N_0)=\sigma_{ap}(N_0)=\Zp\subsetneq D_1,\qquad
\sigma_p(N_0)=\NN,
\]
\[
\ker(N_0-nI)=\Cp\cdot x^n\quad(n\in\NN).
\]
\end{prop}

\begin{proof}
Since $N_0 x^n=nx^n$ and $|n|_p\le1$ with equality at $n=1$, we have
$\norm{N_0^k}=1$ for all $k\ge1$, hence $\norm{N_0}=\rho(N_0)=1$. Comparing
coefficients gives $\sigma_p(N_0)=\NN$ with one-dimensional eigenspaces
$\Cp\cdot x^n$. Because $\NN$ is dense in $\Zp$, monomials provide approximate
eigenvectors at every $z\in\Zp$, so $\Zp\subseteq\sigma_{ap}(N_0)\subseteq\sigma(N_0)$.
For $z\notin\Zp$, $\delta(z):=\inf_{n\ge0}|n-z|_p=\dist(z,\Zp)>0$ since $\Zp$
is closed in $\Cp$; dividing the $n$-th coefficient by $n-z$ defines a bounded
two-sided inverse of $N_0-zI$ of norm $\delta(z)^{-1}$.
\end{proof}

In particular, the countable point spectrum of $N_0$ is dense in $\Zp$,
a compact set with empty interior in $\Cp$. This distinction between
$\Zp$ and $\OO$ will also govern the oscillator spectrum.

\paragraph{The commutation relation and the factorial deficit.}

\begin{rem}\label{rem:wintner}
Over $\mathbb C$, the Wintner--Wielandt theorem \cite{Wintner,Wielandt}
rules out bounded operators $A,B$ satisfying $[A,B]=I$ on a nonzero Banach
space. Indeed, $[A,B^n]=nB^{n-1}$ first implies inductively that $B^n\ne0$
for every $n$, and then gives $n\le2\norm{A}\norm{B}$ by taking norms and
cancelling $\norm{B^{n-1}}$. Over $\Cp$ the factor $|n|_p\le1$ gives no
such contradiction. On polynomials, the product rule gives
$[\partial_x,M_x]=I$, and boundedness extends the relation to all of $T_R$.
The factorial deficit is expressed by
$\rho(\partial_x)=r_p/R<R^{-1}=\norm{\partial_x}$ and
$\rho(\partial_x^2)=r_p^2/R^2<R^{-2}=\norm{\partial_x^2}$. This exact gap
between operator norm and power-growth radius reappears in the second-order
recurrence of the oscillator below.
\end{rem}

\section{The \texorpdfstring{$p$}{p}-adic oscillator and its arithmetic spectral bands}
\label{sec:osc}

Retain the notation of \eqref{eq:osc-params}--\eqref{eq:critical-intro}: for
$\lambda_c,d\in\Cp^\times$, choose $c\in\Cp^\times$ with $c^2=d/\lambda_c$, put
\[
\begin{aligned}
G&=\lambda_c\partial_x^2-dx^2\in L(T_R),\qquad \omega=\lambda_c c,\\
q&=|c|_p R^2,\qquad u=q^2=|d/\lambda_c|_p R^4,\qquad v=-\log_p q,
\end{aligned}
\]
and assume the \emph{admissible (weak-potential) regime} $q<r_p$, equivalently
$u<r_p^2$ or $v>b_p=1/(p-1)$. After Gaussian conjugation and division by
$\lambda_c$, the diagonal entries are dense in $c\Zp$, not in the whole disc
$D_{|c|_p}$. We show that the distance of $\eta=z/\omega$ to $\Zp$ controls
both the convergence of the eigenfunction series and the norm estimates
needed to construct the resolvent. The same truncated valuation average
$W$ from \eqref{eq:W-intro} enters both calculations.

\subsection{Gaussian conjugation and the Hermite skeleton}

\begin{prop}\label{prop:gaussconj}
Suppose $q=|c|_pR^2<r_p$ (equivalently $u<r_p^2$). Multiplication by
$e_p(cx^2/2)$ defines an isometric isomorphism $S\in GL(T_R)$ with inverse
multiplication by $e_p(-cx^2/2)$, and
\begin{equation}\label{eq:conj}
S^{-1}GS=\lambda_c H_c,\qquad H_c:=\partial_x^2+c(2N_0+I)=\partial_x^2+2cx\partial_x+c.
\end{equation}
Conversely, for $q\ge r_p$, the series $e_p(cx^2/2)$ does not belong to $T_R$.
\end{prop}

\begin{proof}
Since $p$ is odd, $|2|_p=1$ and $\norm{cx^2/2}_R=q$. Lemma~\ref{lem:gauss}
shows that $e_p(cx^2/2)\in T_R$ if and only if $q<r_p$, in which case $S$ and
$S^{-1}$ are isometric isomorphisms of $T_R$. By the product rule,
$S^{-1}\partial_x S=\partial_x+cx$, hence
$S^{-1}\partial_x^2 S=(\partial_x+cx)^2=\partial_x^2+2cx\partial_x+c+c^2x^2$.
Multiplying by $\lambda_c$ and subtracting $dx^2=\lambda_c c^2x^2$ gives
\eqref{eq:conj}.
\end{proof}

Because $S$ is an isometry, $\sigma(G)=\lambda_c\sigma(H_c)$,
$\sigma_p(G)=\lambda_c\sigma_p(H_c)$, $\sigma_{ap}(G)=\lambda_c\sigma_{ap}(H_c)$,
and all eigenspace dimensions and range properties (density, closedness) are
preserved.

\begin{lem}[Hermite eigenfunctions]\label{lem:hermite}
Under $q<r_p$, put $\varepsilon(x):=e_p(-cx^2)\in T_R^\times$. For any
polynomial $P$, $H_c(P\varepsilon)=\varepsilon(P''-2cxP'-cP)$. The monic
polynomials $P_k,Q_k$ defined by $P_0=Q_0=1$, $P_1=Q_1=x$, and
\[
P_{k+1}=xP_k-\frac{k}{2c}P_{k-1},\qquad Q_{k+1}=xQ_k+\frac{k}{2c}Q_{k-1}
\qquad(k\ge1)
\]
satisfy $H_c(P_k\varepsilon)=-c(2k+1)P_k\varepsilon$ and
$H_c Q_k=c(2k+1)Q_k$. Since $2$ is a unit in $\Zp$, the closure of this
explicit eigenvalue set in $\Cp$ is
\[
\overline{\{\pm c(2k+1):k\ge0\}}^{\,\Cp}=c\Zp\subsetneq D_{|c|_p}.
\]
\end{lem}

\begin{proof}
Direct differentiation gives $\varepsilon'=-2cx\varepsilon$ and
$\varepsilon''=(-2c+4c^2x^2)\varepsilon$, yielding
$H_c(P\varepsilon)=\varepsilon(P''-2cxP'-cP)$. For $s\in\{-1,1\}$, put
\[
H_{sc}=\partial_x^2+sc(2N_0+I),\qquad
R_s=M_x+\frac{s}{2c}\partial_x,\qquad F_{s,k}=R_s^k1.
\]
The commutation relation $[\partial_x,M_x]=I$ gives
\[
[\partial_x,R_s]=I,\qquad [H_{sc},R_s]=2scR_s.
\]
The first identity yields $F'_{s,k}=kF_{s,k-1}$ for $k\ge1$. Thus
$F_{s,0}=1$, $F_{s,1}=x$ and
$F_{s,k+1}=xF_{s,k}+skF_{s,k-1}/(2c)$, so $F_{-1,k}=P_k$ and $F_{1,k}=Q_k$.
The second identity and $H_{sc}1=sc$ give
$H_{sc}F_{s,k}=sc(2k+1)F_{s,k}$ by induction. For $s=-1$, multiplication
by $\varepsilon$ now gives the asserted eigenfunction of $H_c$.
Because $2\in\Zp^\times$, the
odd positive integers $\{2k+1:k\ge0\}$ are dense in $\Zp$, so the closure of
$\{\pm c(2k+1):k\ge0\}$ is $c\Zp$, which is strictly smaller than the closed
disc $D_{|c|_p}=c\OO$ in $\Cp$.
\end{proof}

This closure $c\Zp$ (giving $\omega\Zp$ for $G$) forms the \emph{skeleton} of
the spectrum, but by itself determines neither the full spectrum nor the width
of its neighbourhood.

\subsection{Truncated valuations and the uniform block estimate}

For $z\in\Cp$, set $\mu:=z/\lambda_c$ and $\eta:=\mu/c=z/\omega$. Comparing
coefficients in $H_c f=\mu f$ for $f=\sum_{n\ge0}a_nx^n$ gives the two-term
recurrence
\begin{equation}\label{eq:rec}
(n+2)(n+1)a_{n+2}=c\big(\eta-(2n+1)\big)a_n\qquad(n\ge0).
\end{equation}
The even and odd parity subspaces are closed and complementary in $T_R$. In
parity $e\in\{0,1\}$, normalizing $a_e=1$ yields the unique formal solution up
to scalar multiples:
\begin{equation}\label{eq:coeff}
a_{2k+e}=\frac{c^k}{(2k+e)!}\prod_{j=0}^{k-1}(\eta-4j-2e-1)\qquad(k\ge0).
\end{equation}
For $\eta\in\Cp$, define its depth relative to $\Zp$ by
\[
t(\eta):=-\log_p\dist(\eta,\Zp),\qquad -\log_p 0:=+\infty.
\]
The infimum defining $\dist(\eta,\Zp)$ is attained because $\Zp$ is compact.
The uniformity of the following estimate in the starting index $l$ and offset
$A$ is essential for the resolvent in Section~\ref{sec:osc-proof}, whereas the
eigenvalue recurrence alone only tests blocks starting at $l=0$.

\begin{lem}[Truncation and averaging]\label{lem:block}
Let $A,B\in\Zp$ with $|B|_p=1$, and let $\eta\in\Cp$ with $t=t(\eta)$. For
integers $l\ge0$ and $k\ge1$, put
\[
U_{l,k}:=\sum_{j=l}^{l+k-1}v_p(\eta-A-Bj).
\]
If $t$ is finite, then
\begin{equation}\label{eq:block}
\big|U_{l,k}-kW(t)\big|\le C_t,\qquad
C_t:=\begin{cases}0,& t\le0,\\ \lceil t\rceil,& t>0,\end{cases}
\end{equation}
where $W$ is the function in \eqref{eq:W-intro} and the constant $C_t$ depends
only on $t$ (uniformly in $A,B,l,k$). If $\eta\in\Zp$ (i.e.\ $t=+\infty$), then
$U_{l,k}\ge v_p(k!)$, with the sum allowed to be $+\infty$.
\end{lem}

\begin{proof}
Choose $y\in\Zp$ nearest to $\eta$, so $v_p(\eta-y)=t$. For finite $t$ and any
$n\in\Zp$,
\begin{equation}\label{eq:trunc}
v_p(\eta-n)=\min\{t,\,v_p(y-n)\}.
\end{equation}
Indeed, if $t\ne v_p(y-n)$ the ultrametric triangle equality gives
\eqref{eq:trunc} directly; if $t=v_p(y-n)$, any strict increase
$v_p(\eta-n)>t$ would contradict the minimality of $\dist(\eta,\Zp)=p^{-t}$.
When $t\le0$, $\min\{t,v_p(y-n)\}=t$ for every $n\in\Zp$, so $U_{l,k}=kt=kW(t)$
and $C_t=0$. When $t=m+\theta>0$ with $m\in\NN$ and $0\le\theta<1$,
\eqref{eq:trunc} rewrites as
\[
v_p(\eta-n)=\sum_{r=1}^{m}\mathbf 1_{n\equiv y\bmod p^r}
+\theta\,\mathbf 1_{n\equiv y\bmod p^{m+1}}.
\]
At each level $r\ge1$, since $|B|_p=1$, the congruence
$A+Bj\equiv y\pmod{p^r}$ selects a single residue class modulo $p^r$. Any
contiguous block of $k$ integers $j\in\{l,\dots,l+k-1\}$ contains either
$\lfloor k/p^r\rfloor$ or $\lceil k/p^r\rceil$ members of that class, differing
from $k/p^r$ by strictly less than $1$. Summing over $1\le r\le m$ (and adding
the fractional level $r=m+1$ with weight $\theta\in[0,1)$ when $\theta>0$)
yields $|U_{l,k}-kW(t)|\le C_t$, with $C_t=\lceil t\rceil$ independent of
$A,B,l,k$. Finally, when $\eta\in\Zp$, we have $y=\eta$ and summing the lower
counts $\lfloor k/p^r\rfloor$ over all $r\ge1$ gives
$U_{l,k}\ge\sum_{r\ge1}\lfloor k/p^r\rfloor=v_p(k!)$.
\end{proof}

\begin{rem}\label{rem:haar-count}
For any $y\in\Zp$ and $t\in\mathbb R\cup\{+\infty\}$,
\[
W(t)=\int_{\Zp}\min\{t,v_p(y-n)\}\,dn,
\]
where $dn$ is real Haar probability measure. For $t\le0$ the integrand is
constant. Each residue class modulo $p^r$ has measure $p^{-r}$, so the
indicator expansion above gives the integral for $0<t<+\infty$;
monotone convergence gives the value $b_p$ at
$+\infty$. In the eigenvalue problem it is $t=t(\eta)$, not $|\eta|_p$
alone, that determines this average. The uniform error in \eqref{eq:block}
will matter when the leading exponential growth cancels.
\end{rem}

\begin{prop}[The binomial radius]\label{prop:binomial}
Let $\mathcal R(\eta)$ be the smaller of $1$ and the radius of convergence
of $\sum_{k\ge0}\binom{\eta}{k}X^k$. Then
\[
 \mathcal R(\eta)=p^{W(t(\eta))-b_p}.
\]
\end{prop}
\begin{proof}
For finite $t=t(\eta)$, Lemma~\ref{lem:block} with $A=0$, $B=1$ gives
\[
 v_p\binom{\eta}{k}=k(W(t)-b_p)+b_p s_p(k)+O_t(1).
\]
Take $k$-th roots of the absolute values. For $\eta\in\Zp$ the coefficients
are integral by continuity from $\NN$, and the cap at one applies even
when the series terminates.
\end{proof}

The series is the solution of $(1+X)f'=\eta f$ with $f(0)=1$.
For $t<0$ the formula gives $r_p p^t$; for $0\le t<\infty$, setting
$\ell=\lfloor t\rfloor+1$ gives $(p^{t-\ell}r_p)^{1/p^\ell}$.
These are precisely the values of the convergence radius divided by $r$
for the Euler equation $S\,df/dS=\eta f$ at the Gauss point $x_{0,r}$
\cite[Lemma~5.35 of the arXiv version, v3]{Az24}.
Here $r$ is the radius of the Gauss point, not the radius $R$ of our
Tate algebra. We shall only use the elementary computation above.

\subsection{Proof of the arithmetic band theorem}
\label{sec:osc-proof}

Recall $b_p=1/(p-1)$, $q=|c|_p R^2$, $v=-\log_p q>b_p$,
$t_*=W^{-1}(2b_p-v)$ and $\Delta=|\omega|_p p^{-t_*}$. For finite $t\in\mathbb R$
define the drift
\begin{equation}\label{eq:drift}
\gamma(t):=v+W(t)-2b_p.
\end{equation}
Because $W$ is strictly increasing, $\gamma(t)>0\iff t>t_*$,
$\gamma(t)=0\iff t=t_*$, and $\gamma(t)<0\iff t<t_*$. Notice that
$\dist(z,\omega\Zp)<\Delta\iff t(\eta)>t_*$ and
$\dist(z,\omega\Zp)=\Delta\iff t(\eta)=t_*$.

\begin{thm}[Arithmetic spectral bands of the oscillator]\label{thm:osc}
Let $p$ be odd and $q=|c|_pR^2<r_p$ (equivalently $u=|d/\lambda_c|_pR^4<r_p^2$).
Then on $T_R$,
\begin{align*}
\sigma(G)=\sigma_{ap}(G)&=\{z\in\Cp:\dist(z,\omega\Zp)\le\Delta\},\\
\sigma_p(G)&=\{z\in\Cp:\dist(z,\omega\Zp)<\Delta\}.
\end{align*}
Every eigenvalue has $\dim_{\Cp}\ker(G-zI)=2$. At equality
$\dist(z,\omega\Zp)=\Delta$, the operator $G-zI$ is injective with dense
nonclosed range. Outside the closed tube, $G-zI$ has a bounded two-sided
inverse. Moreover,
\[
\rho(G)=\lim_{n\to\infty}\norm{G^n}^{1/n}=\sup_{z\in\sigma(G)}|z|_p
=\max\{|\lambda_c|_p r_p^2 R^{-2},\ |\omega|_p\}.
\]
\end{thm}

\begin{proof}
By Proposition~\ref{prop:gaussconj}, it suffices to prove the corresponding
statements for $H_c$ with spectral parameter $\mu=z/\lambda_c=c\eta$ and scale
by $\lambda_c$ at the end. Write $t=t(\eta)$.

\emph{Step 1 (Strictly inside the tube: $t>t_*$).}
For the formal coefficients $a_{2k+e}$ in \eqref{eq:coeff}, define the
negative logarithm of the weighted coefficient relative to the initial term:
\[
E_{k,e}:=-\log_p\big(|a_{2k+e}|_p R^{2k}\big)
=k v+U_{0,k}^{(e)}-v_p\big((2k+e)!\big),
\]
where $U_{0,k}^{(e)}=\sum_{j=0}^{k-1}v_p(\eta-4j-2e-1)$ and
$E_{k,e}=+\infty$ for a zero coefficient. This definition does not require
$R\in|\Cp^\times|$. If $t$ is finite, Lemma~\ref{lem:block}
(with $A=2e+1$, $B=4\in\Zp^\times$) and Lemma~\ref{lem:legendre} give
\begin{equation}\label{eq:cost}
E_{k,e}=k\gamma(t)+b_p\big(s_p(2k+e)-e\big)+\varepsilon_{k,e},\qquad
|\varepsilon_{k,e}|\le C_t.
\end{equation}
Since $s_p(2k+e)=O(\log(k+1))$, we have $E_{k,e}\to+\infty$ whenever
$\gamma(t)>0$ (i.e.\ $t>t_*$), and $E_{k,e}\to-\infty$ whenever $\gamma(t)<0$
(i.e.\ $t<t_*$). If instead $\eta\in\Zp$ ($t=+\infty$), the lower bound
$U_{0,k}^{(e)}\ge v_p(k!)$ of Lemma~\ref{lem:block} gives
\[
E_{k,e}\ge k(v-b_p)+b_p\big(s_p(2k+e)-s_p(k)-e\big)\longrightarrow+\infty,
\]
since $v>b_p$ and $s_p(k)=O(\log(k+1))$. Thus even when one parity
terminates at a Hermite polynomial, the opposite parity still converges.
Consequently, for all $t>t_*$ both formal parity series belong to $T_R$, and
$\dim_{\Cp}\ker(H_c-\mu I)=2$.

\emph{Step 2 (The equality layer: $t=t_*$).}
Suppose $t=t_*$. This is finite, so $\eta\notin\Zp$ and the diagonal entries
$c(2n+1-\eta)$ of $H_c-\mu I$ are all nonzero. In \eqref{eq:cost} the linear
drift $\gamma(t_*)$ vanishes. Along the subsequence $k=p^L$ ($L\ge1$), we have
$s_p(2p^L+e)=2+e$ (as $p$ is odd), so $E_{p^L,e}\le 2b_p+C_{t_*}$ stays bounded
above and neither normalized parity series belongs to $T_R$. Since the formal
solution space in each parity is at most one-dimensional, $H_c-\mu I$ is
injective.

To exhibit approximate null vectors, use the even coefficients of
\eqref{eq:coeff} truncated at $K:=p^L-1$ ($L\ge1$):
\[
P_L(x):=\sum_{k=0}^{K}a_{2k}x^{2k}\in T_R,\qquad \norm{P_L}_R\ge|a_0|_p=1.
\]
Since $p^L-2$ is obtained from $p^L-1$ by decreasing its units digit by one,
$s_p(2K)=1+s_p(p^L-2)=L(p-1)$ for every $L\ge1$.
Equation~\eqref{eq:cost} therefore gives
\[
E_{K,0}=b_p s_p(2K)+\varepsilon_{K,0}\ge L-C_{t_*},\qquad
|a_{2K}|_p R^{2K}\le p^{C_{t_*}-L}.
\]
By exact cancellation of the recurrence \eqref{eq:rec} up to degree $2K-2$,
\begin{equation}\label{eq:residual}
(H_c-\mu I)P_L=c(4K+1-\eta)a_{2K}x^{2K}.
\end{equation}
Hence $\norm{(H_c-\mu I)P_L}_R\le |c|_p\max(1,|\eta|_p)\,p^{C_{t_*}-L}\to0$
while $\norm{P_L}_R\ge1$, proving $\mu\in\sigma_{ap}(H_c)\setminus\sigma_p(H_c)$.
The use of two subsequences is essential to this argument: bounded digit sums
prevent the coefficients from tending to zero, whereas large digit sums
make the residual of a suitable truncation small.
Moreover, on each finite-dimensional subspace $\Cp[x]_{\le n}$ of polynomials
of degree at most $n$, $H_c-\mu I$ is upper triangular in the monomial basis
with nonzero diagonal entries $c(2m+1-\eta)$, hence bijective on
$\Cp[x]_{\le n}$. Thus $\operatorname{range}(H_c-\mu I)$ contains $\Cp[x]$ and
is dense in $T_R$. If this range were closed, $H_c-\mu I$ would be bijective
and hence bounded below by the open mapping theorem, contradicting
\eqref{eq:residual}. Conjugation by $S$ transports all range properties to
$G-zI$ (with dense subspace $S\Cp[x]$).

\emph{Step 3 (Strictly outside the tube: $t<t_*$).}
Assume $t<t_*$, so $\dist(\eta,\Zp)=p^{-t}>0$. Write
\[
\Lambda:=c(2N_0+I-\eta I),\qquad \Pi:=\Lambda^{-1}\partial_x^2,\qquad H_c-\mu I=\Lambda(I+\Pi).
\]
As in Proposition~\ref{prop:number}, $\Lambda$ has a bounded diagonal inverse on
$T_R$ with $\norm{\Lambda^{-1}}=(|c|_p\dist(\eta,\Zp))^{-1}=|c|_p^{-1}p^t$. For any
$k\ge1$ and $n\ge2k$, direct iteration gives
\[
\Pi^k x^n=\frac{n!}{(n-2k)!}\frac{x^{n-2k}}{c^k\prod_{j=1}^{k}\big(2(n-2j)+1-\eta\big)},
\]
while $\Pi^k x^n=0$ for $n<2k$. The numerator is $(2k)!\binom{n}{2k}$ with
$|\binom{n}{2k}|_p\le1$. The denominator factors involve the arithmetic
progression $2(n-2k)+1+4r$ ($0\le r<k$) of step $4$ and length $k$. Because
Lemma~\ref{lem:block} is uniform in the initial offset $A=2(n-2k)+1$, we have
for every $n\ge2k$:
\[
\frac{\norm{\Pi^k x^n}_R}{\norm{x^n}_R}
\le |(2k)!|_p\, q^{-k}\, p^{kW(t)+C_t}.
\]
Taking the supremum over monomials (which determines the operator norm on $T_R$
by the Gauss norm and density of polynomials) yields
\begin{equation}\label{eq:res-B}
\norm{\Pi^k}\le p^{C_t}\, q^{-k}|(2k)!|_p\,p^{kW(t)}
=p^{C_t}\, p^{b_p s_p(2k)}\, p^{k\gamma(t)}.
\end{equation}
Taking $k$-th roots gives $\rho(\Pi)\le p^{\gamma(t)}<1$, because $\gamma(t)<0$.
(In fact $\rho(\Pi)=p^{\gamma(t)}$ by testing $x^{2k}$ and using the lower
discrepancy bound in \eqref{eq:block}.) Therefore the operator Neumann series
\[
(H_c-\mu I)^{-1}=\sum_{k\ge0}(-\Pi)^k\Lambda^{-1}
\]
converges in $L(T_R)$ and defines a bounded two-sided inverse of $H_c-\mu I$.

\emph{Step 4 (Power growth and spectral radius).}
Steps 1--3 establish the claimed descriptions of $\sigma(G)$, $\sigma_p(G)$ and
$\sigma_{ap}(G)$. To compute $\rho(H_c)$ directly, write $H_c=L+J$ with
$L=\partial_x^2$ and $J=c(2N_0+I)$. A word of length $n$ in $L$ and $J$
containing $k$ factors of $L$ sends $x^m$ ($m\ge2k$) to a scalar multiple of
$x^{m-2k}$ whose derivative factors multiply to $m!/(m-2k)!=(2k)!\binom{m}{2k}$
irrespective of the placement of the $n-k$ diagonal factors $J$, each of which
has modulus at most $|c|_p$. By the ultrametric inequality,
\begin{equation}\label{eq:powerbound}
\norm{H_c^n}\le\max_{0\le k\le n}|c|_p^{n-k}|(2k)!|_p R^{-2k}.
\end{equation}
In Lemma~\ref{lem:legendre}, $p^{b_p s_p(2k)}\le p^{b_p (p-1)(\log_p(2n+1)+1)}=p(2n+1)$
for $0\le k\le n$, so taking $n$-th roots gives
$\rho(H_c)\le\max\{|c|_p,\,r_p^2/R^2\}$. Conversely, $H_c^n(1)=c^n$ gives
$\norm{H_c^n}\ge|c|_p^n$, while the constant term of $H_c^n(x^{2n})$ is
$(2n)!$ (since every word containing at least one factor of $J$ has degree
$\ge2$), giving $\norm{H_c^n}\ge|(2n)!|_p R^{-2n}$ and hence
$\rho(H_c)\ge\max\{|c|_p,\,r_p^2/R^2\}$.

Finally, for $\sup_{z\in\sigma(G)}|z|_p$, observe that every point of the
closed tube has $|z|_p\le\max\{|\omega|_p,\Delta\}$, and the supremum equals
$\max\{|\omega|_p,\Delta\}$ (taking $z=\omega\in\sigma(G)$ and points with
$|z|_p\uparrow\Delta$ via density of $|\Cp^\times|$ in $(0,\infty)$). When
$t_*\le0$, \eqref{eq:W-intro}--\eqref{eq:critical-intro} give
$t_*=2b_p-v$, hence
$\Delta=|\omega|_p p^{v-2b_p}=|\lambda_c|_p|c|_p (|c|_p R^2)^{-1} r_p^2
=|\lambda_c|_p r_p^2 R^{-2}\ge|\omega|_p$; when $t_*>0$,
$\Delta<|\omega|_p$ while $|\lambda_c|_p r_p^2 R^{-2}<|\omega|_p$. Scaling by
$\lambda_c$ completes the proof.
\end{proof}

\subsection{Higher-order operators}

The two parity classes of the oscillator are a special case of a general mechanism. The next theorem treats order $m$ prime to $p$ with an affine Euler term. The offset $A$ and the unit $B$ do not affect the spectral geometry; the $m$ residue classes modulo $m$ replace the two parities.

\begin{thm}[Spectral classification]\label{thm:affine}
Let $m\ge1$, $p\nmid m$, $A\in\Zp$, $B\in\Zp^\times$, $c\in\Cp^\times$,
and set
\[
 H=\partial_x^m+c(AI+BN_0),\quad q_m=|c|_p R^m<r_p^{m-1},\quad
 \upsilon_m=-\log_p q_m.
\]
Define $\tau=W^{-1}(mb_p-\upsilon_m)$ and $\Delta_m=|c|_p p^{-\tau}$. Then
\begin{align*}
 \sigma(H)=\sigma_{ap}(H)&=\{\mu:\dist(\mu,c\Zp)\le\Delta_m\},\\
 \sigma_p(H)&=\{\mu:\dist(\mu,c\Zp)<\Delta_m\}.
\end{align*}
Equivalently, $\mu=c\eta$ lies in the spectrum precisely when
$\mathcal R(\eta)\ge q_m/r_p^{m-1}$, with strict inequality for the point
spectrum. Every eigenspace has dimension $m$. At equality $H-\mu I$ is
injective with dense nonclosed range. Moreover,
\[
 \rho(H)=\sup_{\mu\in\sigma(H)}|\mu|_p=\max\{|c|_p,r_p^m R^{-m}\}.
\]
\end{thm}

\begin{proof}
Since $\upsilon_m>(m-1)b_p$, the argument of $W^{-1}$ is less than $b_p$.
Write $t=t(\eta)$, $\eta=\mu/c$, and
\[
 \gamma_m(t)=\upsilon_m+W(t)-mb_p.
\]
This is positive precisely when $t>\tau$, or equivalently when
$\mathcal R(\eta)>q_m/r_p^{m-1}$ by Proposition~\ref{prop:binomial}.

\emph{Step 1: Formal solutions.}
The closed subspaces supported in each degree class $e$ modulo $m$
are invariant and their direct sum is $T_R$. Comparing coefficients of
$x^n$ in $Hf=\mu f$ yields
\[
 \frac{(n+m)!}{n!}a_{n+m}=c(\eta-A-Bn)a_n.
\]
For $0\le e<m$, normalizing $a_e=1$ gives the unique solution in that
class with this initial value:
\begin{equation}\label{eq:coeff-affine}
 a_{mk+e}=\frac{e!c^k}{(mk+e)!}\prod_{j=0}^{k-1}(\eta-A-Be-Bmj).
\end{equation}
Let $U_k^{(e)}$ be the sum of valuations of the factors in the product.
Since $Bm$ is a unit, Lemma~\ref{lem:block} applies. For finite $t$,
Legendre's formula gives
\begin{align}
 E_{k,e}&:=-\log_p(|a_{mk+e}|_pR^{mk})\notag\\
 &=k\upsilon_m+U_k^{(e)}+v_p(e!)-v_p((mk+e)!)\notag\\
 &=k\gamma_m(t)+b_p\big(s_p(mk+e)-s_p(e)\big)+\varepsilon_{k,e},
 \qquad |\varepsilon_{k,e}|\le C_t.\label{eq:cost-affine}
\end{align}
The digit term is $O_m(\log(k+2))$. If $t=+\infty$, the bound
$U_k^{(e)}\ge v_p(k!)$ gives instead
\[
 E_{k,e}\ge k(\upsilon_m-(m-1)b_p)+b_p\big(s_p(mk+e)-s_p(e)-s_p(k)\big),
\]
with $E_{k,e}=+\infty$ at a zero coefficient. Thus for $t>\tau$ all
$m$ series belong to $T_R$, giving precisely $m$ independent eigenvectors.

\emph{Step 2: Equality.}
If $t=\tau$, then $\eta\notin\Zp$, so no factor vanishes. For $p^L>m$,
$s_p(mp^L+e)=s_p(m)+s_p(e)$. Hence $E_{p^L,e}$ is bounded above for
every $e$, and no nonzero formal solution belongs to $T_R$.
For a different sequence take $K=p^L-1$. Splitting the base-$p$ expansion
at position $L$ gives
\[
 s_p(mK)=s_p(m-1)+s_p(p^L-m)=L(p-1),
\]
since $p^L-m=(p^L-1)-(m-1)$ is the digitwise complement of $m-1$.
For $P_L=\sum_{k=0}^K a_{mk}x^{mk}$ in the class $e=0$, cancellation gives
\[
 (H-\mu I)P_L=c(A+BmK-\eta)a_{mK}x^{mK}.
\]
By \eqref{eq:cost-affine} the residual norm is at most
$|c|_p\max(1,|\eta|_p)p^{C_t-L}$, whereas $\norm{P_L}_R\ge1$.
This proves approximate point spectrum membership. On every finite degree
polynomial space the matrix is triangular with nonzero diagonal. Its range
therefore contains all polynomials and is dense. If the range were closed,
the open mapping theorem \cite{Rooij} would give a bounded inverse,
contradicting the residual estimate.

\emph{Step 3: Resolvent.}
Let $t<\tau$. Put $J=c((A-\eta)I+BN_0)$ and $F=J^{-1}\partial_x^m$.
Since $A+B\NN$ is dense in $\Zp$, $J$ has bounded diagonal inverse with
$\norm{J^{-1}}=|c|_p^{-1}p^t$. For $n\ge mk$ we have
\[
 F^kx^n=\frac{n!}{(n-mk)!}
 \frac{x^{n-mk}}{c^k\prod_{j=1}^k(A+B(n-mj)-\eta)},
\]
and the result is zero for $n<mk$. The denominator samples a block with
initial offset $A+B(n-mk)$ and step $Bm$. The numerator is
$(mk)!\binom{n}{mk}$. Taking the supremum over monomials, valid by the
Gauss norm and density, gives for $k\ge0$
\begin{equation}\label{eq:res-affine}
 \norm{F^k}\le p^{C_t}q_m^{-k}|(mk)!|_p p^{kW(t)}
 =p^{C_t+b_p s_p(mk)+k\gamma_m(t)}.
\end{equation}
Testing on $x^{mk}$ and using the opposite discrepancy bound yields
$\rho(F)=p^{\gamma_m(t)}<1$. Consequently
\begin{equation}\label{eq:inverse-affine}
 (H-\mu I)^{-1}=\sum_{k\ge0}(-F)^kJ^{-1}
\end{equation}
converges in operator norm because $H-\mu I=J(I+F)$. This completes the
spectral classification.

\emph{Step 4: Power growth.}
A word in the two summands of $H$ with $k$ derivative factors sends $x^j$
to zero if $j<mk$; otherwise the derivative factors give
$(mk)!\binom{j}{mk}$ regardless of their positions. Each remaining factor
has modulus at most $|c|_p$. Thus
\[
 \norm{H^n}\le\max_{0\le k\le n}|c|_p^{n-k}|(mk)!|_pR^{-mk}.
\]
Since $p^{b_p s_p(mk)}\le p(mk+1)$, taking $n$-th roots gives the asserted
upper bound. For the reverse bound, $c$ belongs to the spectrum, and the
constant term of $H^n x^{mn}$ is $(mn)!$. Finally the supremum of the
spectral moduli is $\max(|c|_p,\Delta_m)$ by density of the value group. If
$\tau\le0$, then $\Delta_m=r_p^m R^{-m}$, while for $\tau>0$ both $\Delta_m$ and
$r_p^m R^{-m}$ are smaller than $|c|_p$.
\end{proof}

\subsection{Band geometry and splitting thresholds}

\begin{prop}[Band decompositions and splitting thresholds]\label{prop:bands}
Assume $q<r_p$ ($u<r_p^2$) and put $w=z/\omega$.
\begin{enumerate}
\item[(1)] \emph{Single-disc regime ($u<r_p^4$, equivalently $t_*<0$):}
$\Delta=|\lambda_c|_p r_p^2 R^{-2}>|\omega|_p$, and
$\sigma(G)=D_\Delta$, $\sigma_p(G)=D^-_\Delta$.
\item[(2)] \emph{First threshold ($u=r_p^4$, equivalently $t_*=0$):}
$\Delta=|\omega|_p$, so $\sigma(G)=D_{|\omega|_p}$ is still a closed disc,
while the point spectrum is
\begin{equation}\label{eq:residue-split}
\sigma_p(G)=\bigsqcup_{j=0}^{p-1}\{z\in\Cp:|z-\omega j|_p<|\omega|_p\}.
\end{equation}
Thus the outer sphere $\{|z|_p=|\omega|_p\}$ contains both eigenvalues (those
whose scaled reduction $\overline{z/\omega}$ lies in $\mathbb F_p^\times$) and
non-eigenvalues in $\sigma_{ap}(G)\setminus\sigma_p(G)$ (those with
$\overline{z/\omega}\in\overline{\mathbb F}_p\setminus\mathbb F_p$).
\item[(3)] \emph{Multi-band regime ($r_p^4<u<r_p^2$, equivalently $t_*>0$):}
Write $m=\lfloor t_*\rfloor$ and $M=\lceil t_*\rceil$. Then
\begin{align}
\sigma(G)&=\bigsqcup_{j=0}^{p^M-1}D(\omega j,\Delta),\label{eq:closedbands}\\
\sigma_p(G)&=\bigsqcup_{j=0}^{p^{m+1}-1}\{z\in\Cp:|z-\omega j|_p<\Delta\}.\label{eq:openbands}
\end{align}
Setting $v_m:=b_p(1+p^{-m})$ and
$u_m:=p^{-2v_m}=r_p^{2(1+p^{-m})}$ ($m\ge0$), one has on the interval
$v_{m+1}<v\le v_m$ (equivalently $u_m\le u<u_{m+1}$) the explicit formula
\begin{equation}\label{eq:inverse-t}
t_*=m+p^{m+1}(v_m-v).
\end{equation}
The closed disc count is $p^m$ at $u=u_m$ and $p^{m+1}$ strictly between $u_m$
and $u_{m+1}$. As $u\uparrow r_p^2$, the normalized spectra
$\omega^{-1}\sigma(G)$ converge to $\Zp$ in Hausdorff distance.
\end{enumerate}
\end{prop}

\begin{proof}
(1) For $t_*<0$, $p^{-t_*}>1$, so $\dist(w,\Zp)\le p^{-t_*}\iff|w|_p\le p^{-t_*}$
and similarly for the strict inequality.

(2)--(3) For $t_*\ge0$, two integer centres $j,j'\in\NN$ satisfy
$|j-j'|_p\le p^{-t_*}\iff v_p(j-j')\ge\lceil t_*\rceil=M$, while
$|j-j'|_p<p^{-t_*}\iff v_p(j-j')\ge\lfloor t_*\rfloor+1=m+1$. Every $y\in\Zp$
has a unique integer representative in $\{0,\dots,p^M-1\}$ modulo $p^M\Zp$ (and
in $\{0,\dots,p^{m+1}-1\}$ modulo $p^{m+1}\Zp$). Since ultrametric balls of
equal radius are either disjoint or identical, \eqref{eq:residue-split},
\eqref{eq:closedbands} and \eqref{eq:openbands} follow immediately. Notice that
at integral depth $t_*=m\in\NN$, $M=m$ while $m+1=M+1$, so the closed and
strict disc counts differ by a factor of $p$.

From \eqref{eq:W-intro}, $W(m)=b_p(1-p^{-m})$, so $2b_p-v=W(m)$ holds at
$v=v_m=b_p(1+p^{-m})$. On $[m,m+1)$, $W$ has constant slope $p^{-(m+1)}$,
giving \eqref{eq:inverse-t}. Finally, $\omega^{-1}\sigma(G)$ always contains
$\Zp$ and every point of $\omega^{-1}\sigma(G)$ lies within distance
$p^{-t_*}\to0$ of $\Zp$ as $v\downarrow b_p$ (i.e.\ $u\uparrow r_p^2$), proving
Hausdorff convergence of the normalized spectra to $\Zp$.
\end{proof}

We collect the three regimes in Table~\ref{tab:regimes}.

\begin{table}[t]
\centering
\small
\caption{The three regimes of the oscillator spectrum. Here
$u=|d/\lambda_c|_pR^4$, $v=-\log_p q$, $t_*=W^{-1}(2b_p-v)$,
$\Delta=|\omega|_p p^{-t_*}$ and $\omega^2=\lambda_c d$; in the multi-band regime the discs have radius $\Delta$.}
\label{tab:regimes}
\begin{tabular}{p{0.15\textwidth}p{0.185\textwidth}p{0.085\textwidth}p{0.255\textwidth}p{0.12\textwidth}}
\hline
Regime & Condition & $t_*$ & $\sigma(G)$ & $\rho(G)$\\
\hline
kinetic & $u<r_p^4$ & $t_*<0$ & $D_\Delta$ & $\Delta$\\
threshold & $u=r_p^4$ & $t_*=0$ & $D_{|\omega|_p}$ & $|\omega|_p$\\
multi-band & $r_p^4<u<r_p^2$ & $t_*>0$ &
$p^{\lceil t_*\rceil}$ discs & $|\omega|_p$\\
\hline
\end{tabular}
\end{table}

\begin{rem}\label{rem:band-topology}
The count $p^M$ and the count $p^{m+1}$ in Proposition~\ref{prop:bands} are
counts of disjoint balls in the canonical decompositions \eqref{eq:closedbands}
and \eqref{eq:openbands}, not counts of connected components in the totally
disconnected topology of $\Cp$. Likewise, the equality locus
$\dist(z,\omega\Zp)=\Delta$ is a metric level set rather than a topological
boundary. The distance is attained, so if $\Delta\notin|\Cp^\times|$, this
level set is empty and $\sigma(G)=\sigma_p(G)$. Conversely, suppose
$\Delta\in|\Cp^\times|$. If $t_*\notin\NN$, take $w$ of valuation $t_*$.
No nonzero element of $\Zp$ has this valuation, so $0$ is a nearest point
to $w$ in $\Zp$. If $t_*=m\in\NN$, take $w=p^m\zeta$ with
$\bar\zeta\notin\mathbb F_p$ as in Example~\ref{ex:zeta} below. Again
$\dist(w,\Zp)=p^{-t_*}$, since $\zeta$ is at distance one from $\Zp$.
In both cases $z=\omega w$ belongs to the equality layer.
\end{rem}

\begin{ex}[A non-rational residue class]\label{ex:zeta}
Let $\zeta\in\OO$ be a unit whose residue $\bar\zeta$ lies in
$\mathbb F_{p^2}\setminus\mathbb F_p$. Then $|\zeta-n|_p=1$ for every
$n\in\Zp$, so $t(\zeta)=0$. Both $\omega\zeta$ and $\omega$ have modulus
$|\omega|_p$. While $\omega$ is always an eigenvalue throughout $u<r_p^2$, the
point $\omega\zeta$ is:
\begin{itemize}
\item an eigenvalue for $u<r_p^4$ ($t_*<0$);
\item a non-eigenvalue in $\sigma_{ap}(G)\setminus\sigma_p(G)$ at $u=r_p^4$
($t_*=0$);
\item a resolvent point ($\omega\zeta\notin\sigma(G)$) for $r_p^4<u<r_p^2$
($t_*>0$), where \eqref{eq:res-B} reduces to $\rho(B)=r_p^2/q<1$.
\end{itemize}
In particular, for $r_p^4<u<r_p^2$ the spectrum $\sigma(G)$ is strictly smaller
than the closed disc $D_{|\omega|_p}$.
\end{ex}

\begin{ex}[Thresholds and sample points for $p=3$]\label{ex:three}
Take $p=3$, $R=1$, $\lambda_c=1$, $d=c^2$, and $v=v_3(c)>b_3=1/2$. The first
three threshold values are $v_0=1$, $v_1=2/3$, $v_2=5/9$. The normalized radii
$p^{-t_*}$ and disc counts in the coordinate $w=z/\omega$ are:
\begin{center}
\small
\begin{tabular}{ccccc}
\hline
$v$ & $t_*$ & normalized radius $3^{-t_*}$ & closed discs & open discs\\
\hline
$7/6$ & $-1/6$ & $3^{1/6}$ & $1$ & $1$\\
$1$ & $0$ & $1$ & $1$ & $3$\\
$5/6$ & $1/2$ & $3^{-1/2}$ & $3$ & $3$\\
$2/3$ & $1$ & $3^{-1}$ & $3$ & $9$\\
$11/18$ & $3/2$ & $3^{-3/2}$ & $9$ & $9$\\
\hline
\end{tabular}
\end{center}
At $v=5/6$ the normalized radius is $3^{-1/2}$. Consider the three points
\[
z_1=4\omega,\qquad z_2=\omega(1+\sqrt{3}),\qquad z_3=\omega\zeta,
\]
where $\zeta$ is as in Example~\ref{ex:zeta}. All have modulus $|\omega|_3$.
The distances of $z_i/\omega$ to $\mathbb Z_3$ are respectively $0$,
$3^{-1/2}$ and $1$: for the middle value, $v_3(1-y)$ cannot equal $1/2$
for any $y\in\mathbb Z_3$, and $y=1$ attains the minimum distance.
Thus $z_1$ is an eigenvalue, $z_2$ lies in
$\sigma_{ap}(G)\setminus\sigma_p(G)$, and $z_3$ lies in the resolvent set.
\end{ex}

\subsection{Exponential evolution and a regularized fermionic Hermite sum}

\begin{cor}\label{cor:expconv}
Under the hypotheses of Theorem~\ref{thm:osc}, the norm exponential $\exp(tG)$
converges in $L(T_R)$ if and only if
\[
|t|_p\max\{|\lambda_c|_p r_p^2 R^{-2},\ |\omega|_p\}<r_p.
\]
The boundary is therefore excluded. For $r_p^4\le u<r_p^2$, the condition
becomes $|t\omega|_p<r_p$. This is the convergence domain of
$\sin_p(\omega t)$ and $\cos_p(\omega t)$, which govern the Mehler
propagator in \cite[Theorem~5.4]{BD} and \cite[Proposition~4.3]{SH2}.
\end{cor}

\begin{proof}
Apply Theorem~\ref{thm:exp} to the power-growth radius $\rho(G)$ computed in
Theorem~\ref{thm:osc}. For the usual Taylor series of sine and cosine, the
terms of degrees $p^j$ and $2p^j$, respectively, have moduli $r_p$ and
$r_p^2$ when $|t\omega|_p=r_p$, by Lemma~\ref{lem:legendre}. For larger
arguments these subsequences are unbounded; for smaller ones both series
converge.
\end{proof}

\begin{prop}[Spectral transport]\label{prop:evolution}
Let $t\ne0$ satisfy $|t|_p\rho(G)<r_p$ and put $V_t=\exp(tG)$.
For $\Sigma=\sigma,\sigma_p,\sigma_{ap}$ one has
\[
 \Sigma(V_t)=e_p(t\Sigma(G)).
\]
At corresponding points the eigenspaces and the ranges of the shifted
operators agree. Each disc in the decompositions of
Proposition~\ref{prop:bands} maps to a disc of the same type (open or
closed), with centre $a$ replaced by $e_p(ta)$ and radius $\Delta$
replaced by $|t|_p\Delta$. For $\zeta$ in the resolvent set of $V_t$,
write $d_t(\zeta)=\dist(\zeta,\sigma(V_t))$. Then
\[
 \norm{(V_t-\zeta I)^{-1}}\asymp_{G,t}
 (d_t(\zeta)-|t|_p\Delta)^{-1}
 \qquad\text{as }d_t(\zeta)\downarrow |t|_p\Delta.
\]
\end{prop}
\begin{proof}
Choose $s$ with $\rho(G)<s<r_p/|t|_p$. Evaluation at $G$ is a bounded
unital algebra homomorphism $T_s\to L(T_R)$: for $g=\sum g_n X^n$,
\[
 \norm{g(G)}\le M_s\norm{g}_{T_s},\qquad
 M_s=\sup_{n\ge0}\norm{G^n}s^{-n}<\infty,
\]
and multiplicativity follows by polynomial approximation. If
$|\zeta-1|_p>|t|_p s$, then $e_p(tX)-\zeta$ is a unit of $T_s$ by
constant-term dominance. Otherwise $\zeta=e_p(tz)$ for a unique $z\in D_s$
by Lemma~\ref{lem:ep}. In $T_s$ we have
\[
 e_p(tX)-\zeta=t\zeta(X-z)Q_z(X),\qquad
 Q_z(X)=\sum_{n\ge0}\frac{t^n(X-z)^n}{(n+1)!}.
\]
Since $|(n+1)!|_p\ge r_p^n$, we have
$\norm{Q_z-1}_{T_s}\le |t|_p s/r_p<1$. Thus both $Q_z$ and $Q_z^{-1}$
have norm one, uniformly in $z$. Evaluating at $G$ gives a commuting
invertible factor, proving the assertions about spectra, kernels and
ranges. In particular, for $z\notin\sigma(G)$,
\[
 \frac{\norm{(G-zI)^{-1}}}{|t|_p M_s}
 \le \norm{(V_t-\zeta I)^{-1}}
 \le \frac{M_s}{|t|_p}\norm{(G-zI)^{-1}}.
\]
The map $z\mapsto e_p(tz)$ is a bijective similarity from $D_s$ onto
$D(1,|t|_p s)$, so it carries subdiscs onto subdiscs and gives
$d_t(\zeta)=|t|_p d(z)$ there. Points outside this disc have distance
greater than $|t|_p s>|t|_p\Delta$ from the spectrum. The result now
follows from Theorem~\ref{thm:osc}.
\end{proof}

By Lemma~\ref{lem:hermite} and \eqref{eq:conj}, the functions $SQ_n$ have eigenvalues
$\omega(2n+1)$ for $G$. To compare with the normalization in \cite{SH2},
we use \emph{half} these eigenvalues, $\omega(n+1/2)$, and take alternating
sums over $0\le n<p^L$. This regularization is a scalar identity, not an
operator trace. It requires convergence of the scalar exponentials only,
which need not imply convergence of $\exp(tG/2)$ in operator norm.

\begin{cor}\label{cor:trace}
With $\cosh_p(w):=\frac12(e_p(w)+e_p(-w))$ and $\mu_{-1}$ the fermionic
measure of \cite{SH2} (characterized by $A_{\mu_{-1}}(T)=1/(1+T/2)$),
\[
\lim_{L\to\infty}\sum_{n=0}^{p^L-1}(-1)^n
e_p\!\Big(t\omega\big(n+\tfrac12\big)\Big)
=\int_{\Zp}e_p\!\Big(t\omega\big(y+\tfrac12\big)\Big)\,d\mu_{-1}(y)
=\frac{1}{\cosh_p(t\omega/2)}
\]
for all $t\in\Cp$ with $|t\omega|_p<r_p$.
\end{cor}

\begin{proof}
Write $e:=e_p(t\omega)$, so $|e|_p=1$ and $|1+e|_p=|2+(e-1)|_p=1$ since $p$ is
odd and $|e-1|_p=|t\omega|_p<r_p<1$. Because $p^L$ is odd,
$(-e)^{p^L}=-e_p(p^L t\omega)\to -1$ as $L\to\infty$. Thus
\[
\sum_{n=0}^{p^L-1}(-1)^n e^n=\frac{1-(-e)^{p^L}}{1+e}
\longrightarrow\frac{2}{1+e_p(t\omega)}.
\]
Since $A_{\mu_{-1}}(T)=\frac{2}{2+T}$, substituting $T=e_p(t\omega)-1$ gives
$L_{\mu_{-1}}(t\omega)=\frac{2}{1+e_p(t\omega)}$. Multiplying by
$e_p(t\omega/2)$ gives $2e_p(t\omega/2)/(1+e_p(t\omega))=1/\cosh_p(t\omega/2)$.
\end{proof}

\paragraph{The power-growth radius.}

The first threshold is the only one at which the formula for $\rho(G)$
changes branches. Indeed, the kinetic radius and the potential norm are
\[
 |\lambda_c|_p r_p^2R^{-2}=|\omega|_p\frac{r_p^2}{q},\qquad
 |d|_pR^2=|\omega|_p q.
\]
For $r_p^4\le u<r_p^2$, the radius $\rho(G)=|\omega|_p$ strictly exceeds
the potential norm. It equals the kinetic radius at $u=r_p^4$ and strictly
exceeds it for $u>r_p^4$ in this range.

At each subsequent threshold $u_m$ ($m\ge1$), the point spectrum already
has $p^{m+1}$ open discs, whereas the full spectrum still has $p^m$ closed
discs. For $u_m<u\le u_{m+1}$, the closed-disc count is
$p^{m+1}$. Thus the normalized spectrum approaches $\Zp$ through successive
splittings even though its supremal modulus remains one.

\section{Analytic kernels and the obstruction to reconstruction}
\label{sec:kernels}

A two-variable amplitude such as the propagator of \cite{HK} becomes an
operator on $T_R$ after contraction against a bounded functional. We consider
the case in which the kernel is globally analytic and the functional is fixed.
The resulting operators are completely continuous, which gives the obstruction
to bounded-generator reconstruction.

\subsection{From kernels to operators}

\begin{lem}\label{lem:kernel}
Every $T\in L(T_R)$ determines a uniformly bounded family
$\phi_x\in T_R^\vee$ for $x\in D_R$ by $\phi_x(f)=(Tf)(x)$. The family
is weak-$*$ analytic on $D_R$ in the sense that $x\mapsto\phi_x(f)$ belongs
to $T_R$ for each $f$. It determines $T$ uniquely and is analytic in the
dual norm on $D^-_R$, but need not admit a norm-convergent Tate expansion
on the closed disc.
\end{lem}

\begin{proof}
Evaluation on $D_R$ has norm one, so $\sup_{x\in D_R}\norm{\phi_x}\le\norm T$.
Weak-$*$ analyticity follows from $Tf\in T_R$, and uniqueness follows since
a power series vanishing on a neighbourhood of zero has all coefficients
zero. Let $\ell_n(f)=[x^n]f$. Testing on $x^n$ gives $\norm{\ell_n}=R^{-n}$.
For every $0<r<R$ we have
\[
 r^n\norm{\ell_n\circ T}\le (r/R)^n\norm T\longrightarrow0,
\]
so $\phi_x=\sum_{n\ge0}x^n(\ell_n\circ T)$ in the dual norm on $D_r$.
For $T=I$, however, $R^n\norm{\ell_n}=1$ for all $n$. No other choice of
coefficients is possible, by applying the expansion to each $f$ and using
uniqueness of scalar power series.
\end{proof}

We now fix $\psi\in T_R^\vee$ and take a kernel in the bidisc algebra
\[
 T_{R,R}=T_R\hat\otimes T_R
 =\Big\{\sum_{i,j\ge0}k_{ij}x^iy^j:\ |k_{ij}|_p R^{i+j}\to0
 \text{ as }i+j\to\infty\Big\},
\]
with Gauss norm $\norm{\mathcal K}_{R,R}:=\max_{i,j}|k_{ij}|_pR^{i+j}$. Here
$\hat\otimes$ denotes the completed non-Archimedean projective tensor
product. Membership in $T_{R,R}$ is what we mean by global analyticity on
$D_R\times D_R$.

\begin{prop}\label{prop:Tpsi}
For $\mathcal K\in T_{R,R}$ and $\psi\in T_R^\vee$, the contraction
\begin{equation}\label{eq:kernel}
 (T_\psi f)(x):=\psi_y\big(\mathcal K(x,y)f(y)\big)
\end{equation}
defines an operator on $T_R$ with
$\norm{T_\psi}\le\norm{\mathcal K}_{R,R}\norm{\psi}$. The free Gaussian kernel
$U^{\mathrm{free}}(y,x)=e_p(A(y-x)^2)$ belongs to $T_{R,R}$ if and only if
$|A|_p R^2<r_p$.
\end{prop}

\begin{proof}
Write $\mathcal K(x,y)=\sum_{i\ge0}x^i \mathcal K_i(y)$ with
$\mathcal K_i\in T_R$. Then
$R^i\norm{\mathcal K_i}_R\to0$ and
$\sup_i R^i\norm{\mathcal K_i}_R=\norm{\mathcal K}_{R,R}$. For
$f\in T_R$, the coefficients of
$(T_\psi f)(x)=\sum_{i\ge0}\psi(\mathcal K_i f)x^i$
satisfy
\[
 |\psi(\mathcal K_i f)|_pR^i\le\norm{\psi}\,R^i\norm{\mathcal K_i}_R\norm{f}_R\to0,
\]
which gives both assertions about $T_\psi$. For the Gaussian, the homogeneous
term $A^n(y-x)^{2n}/n!$ has bidisc norm $|A|_p^n R^{2n}/|n!|_p$, since all
binomial coefficients are integral and the coefficient of $y^{2n}$ in
$(y-x)^{2n}$ is one. By Lemma~\ref{lem:legendre}, these norms tend to zero
exactly when $|A|_p R^2<r_p$; at equality the subsequence $n=p^j$ has
constant norm $r_p$.
\end{proof}

\subsection{Complete continuity and bounded generators}

We call an operator on $T_R$ \emph{completely continuous} if it belongs to
the operator-norm closure $\calC(T_R)$ of the finite-rank operators in
$L(T_R)$.

\begin{thm}\label{thm:cc}
For every $\mathcal K\in T_{R,R}$ and $\psi\in T_R^\vee$, the operator $T_\psi$ in
\eqref{eq:kernel} belongs to $\calC(T_R)$. Its classical spectrum is at most
countable, with $0$ the only possible accumulation point, and its Fredholm
determinant $\det(I-zT_\psi)$ is entire on $\Cp$.
\end{thm}

\begin{proof}
With the notation of Proposition~\ref{prop:Tpsi}, each operator
$P_i f:=x^i\psi(\mathcal K_i f)$ has rank at most one and norm at most
$R^i\norm{\mathcal K_i}_R\norm{\psi}\to0$. By the ultrametric inequality,
$T_\psi=\sum_{i\ge0}P_i$ converges in operator norm.

To apply Serre's Fredholm theory even when $R\notin|\Cp^\times|$, choose
$b_n\in\Cp^\times$ with $R^n\le |b_n|_p\le pR^n$ for every $n$, using
density of the value group. Then
\[
 J:T_R\longrightarrow c_0(\NN,\Cp),\qquad
 \sum_{n\ge0}a_nx^n\longmapsto(b_na_n)_{n\ge0},
\]
is a bounded linear isomorphism with bounded inverse. Conjugation by $J$
preserves finite rank, operator-norm convergence and the spectrum. By
\cite[\S\S5--7]{Serre}, the Fredholm determinant of $JT_\psi J^{-1}$ is
entire, and its zeros are precisely the reciprocals of the nonzero spectral
values. This is also the determinant of $T_\psi$, by invariance under change
of coordinates (or by passage to the limit from finite-rank operators).
Since the determinant has constant term one, it has only finitely many
zeros on each closed disc of finite radius, by one-variable Weierstrass
preparation on a slightly larger disc \cite[\S5.2.2]{BGR}. Thus for each
$\varepsilon>0$ only finitely many spectral values have modulus at least
$\varepsilon$.
\end{proof}

\begin{thm}[Obstruction to reconstruction by bounded generators]\label{thm:nogo}
For $\mathcal K\in T_{R,R}$ and $\psi\in T_R^\vee$, the operator $T_\psi$ has no
bounded two-sided inverse on $T_R$. In particular it cannot equal a
norm-convergent exponential $\exp(tG)$ with $G\in L(T_R)$.
\end{thm}

\begin{proof}
Suppose $S\in L(T_R)$ satisfies $ST_\psi=I$. Since $\calC(T_R)$ is a
two-sided ideal, $I\in\calC(T_R)$, so some finite-rank operator $P$ would
satisfy $\norm{I-P}<1$. But $T_R$ is infinite-dimensional, hence there is a
nonzero $f\in\ker P$. Then $\norm{(I-P)f}_R=\norm{f}_R$ gives
$\norm{I-P}\ge1$, a contradiction. By Theorem~\ref{thm:exp}, every
norm-convergent exponential $\exp(tG)$ has bounded inverse $\exp(-tG)$.
\end{proof}

\begin{rem}[Scope of the obstruction]\label{rem:contrast}
The same argument excludes bounded invertibility of compact operators on
infinite-dimensional complex Hilbert spaces. For example, if a self-adjoint
$H$ has an orthonormal eigenbasis with eigenvalues $E_n\to+\infty$ counted
with multiplicity, then for $t>0$ the heat operator $e^{-tH}$ is compact,
injective and has dense range. Its inverse on that range is unbounded:
the inverse eigenvalues $e^{tE_n}$ tend to infinity. Analyticity of a
kernel alone on a noncompact real domain does not imply compactness.
Theorem~\ref{thm:nogo} concerns the realization \eqref{eq:kernel} and
bounded generators on $T_R$; it leaves open unbounded generators,
distribution kernels and other state spaces.
\end{rem}

For the free Gaussian there is a second, quantitative distinction: global
kernel convergence and operator-norm convergence require opposite
inequalities on $|\tau|_p$.

\begin{lem}[Kernel--operator threshold complementarity]\label{lem:complement}
Let $R>0$ and $\tau\in\Cp^\times$.
\begin{enumerate}
\item[(a)] The bivariate Gaussian $e_p((x-y)^2/(2\tau))$ belongs to $T_{R,R}$
if and only if $|\tau|_p>R^2/(|2|_p r_p)$.
\item[(b)] For $G=\lambda_c\partial_x^2$ and $\tau=2t\lambda_c$, the series
$\exp(tG)=\exp(\frac{\tau}{2}\partial_x^2)$ converges in $L(T_R)$ if and
only if $|\tau|_p<|2|_p R^2/r_p$.
\end{enumerate}
For odd $p$, both thresholds equal $R^2/r_p$ and neither series converges
at equality. The same calculation applies for $p=2$, when neither series
converges on $R^2\le|\tau|_2\le4R^2$.
\end{lem}

\begin{proof}
For (a), put $A=1/(2\tau)$ in Proposition~\ref{prop:Tpsi}. For (b),
Lemma~\ref{lem:deriv} gives
$\rho(\frac12\partial_x^2)=|2|_p^{-1}r_p^2/R^2$. Theorem~\ref{thm:exp}
therefore gives convergence exactly when
$|\tau|_p\,|2|_p^{-1}r_p^2/R^2<r_p$. The last assertion uses
$|2|_2=r_2=1/2$.
\end{proof}

\subsection{Three classes of operators}

Table~\ref{tab:classes} compares kernel contractions with exponentials and
convolution operators. For $|h|_p<R$ and $\alpha\in\OO$, write
\[
 \Phi_\alpha(\xi):=e_p\!\left(\alpha\operatorname{Log}_p L_\nu(-h\xi)\right),
 \qquad |\xi|_p\le r_p/R.
\]
The spectrum in the last row follows from Corollary~\ref{cor:strict} below.
In particular, $\Phi_0=1$ and $\Phi_1(\xi)=L_\nu(-h\xi)$.

\begin{table}[htbp]
\centering
\small
\caption{Operators on $T_R$ and their classical spectra.}
\label{tab:classes}
\begin{tabular}{@{}>{\raggedright\arraybackslash}p{0.27\textwidth}>{\raggedright\arraybackslash}p{0.22\textwidth}>{\raggedright\arraybackslash}p{0.39\textwidth}@{}}
\hline
Operator & Invertibility & Spectrum\\
\hline
$U(t)=\exp(tG)$,\newline $|t|_p\rho(G)<r_p$ & Inverse $U(-t)$ &
$0\notin\sigma(U(t))$\\[4pt]
$T_\psi$ in \eqref{eq:kernel} & No bounded inverse &
At most countable; only $0$ can be an accumulation point\\[4pt]
$\Theta_h^{\nu^{*\alpha}}$,\newline $\nu\in K$, $\alpha\in\OO$,
$|h|_p\le R$ & Isometry with inverse at $-\alpha$ &
$\Phi_\alpha(D_{r_p/R})$ for $|h|_p<R$\\
\hline
\end{tabular}
\end{table}

No kernel contraction in the table belongs to either invertible class.
The two invertible classes do overlap: for $\nu=\delta_y$ and $|hy|_p<R$,
$\Theta_h^{\delta_y}=\exp(-hy\partial_x)$ (Theorem~\ref{thm:dirac}).

\begin{rem}[The decimation eigenvalues]\label{rem:rgeigen}
For any bounded operator $T$ on a $\Cp$-Banach space, $\sigma(T)$ is bounded
by $\rho(T)<\infty$. Since $|p^{2-b}|_p=p^{b-2}\to\infty$ as $b\to\infty$,
no such spectrum contains the full family $\{p^{2-b}:b\in\NN\}$ of
\cite{BD}. Changing the Banach norm by introducing weights cannot remove
this obstruction while keeping the operator bounded. One may instead study
finite-degree truncations or an unbounded operator with a specified domain.
\end{rem}

\section{The rigid-analytic flow on potentials}
\label{sec:flow}

For $|h|_p<R$, a spectral mapping theorem for $\calD_R$ gives the spectrum
of each operator in the interpolated convolution flow. At $|h|_p=R$, these
operators need not belong to $\calD_R$, and the orbits are analyzed by moment
polynomials. The final subsection characterizes the measures for which the
induced action on potentials is linear.

\subsection{The overconvergent spectral mapping theorem}

A symbol $\Phi=\Phi(T_c)$ of $T_c\in\calD_R$ is called \emph{overconvergent}
if $\Phi\in T_s$ for some $s>s_0:=r_p/R$.

\begin{thm}[Overconvergent symbol calculus]\label{thm:spectralmap}
Let $T_c=\sum_{k\ge0}c_k\partial^{[k]}\in\calD_R$ have an overconvergent symbol
$\Phi=\Phi(T_c)\in T_s$ ($s>s_0=r_p/R$). Then
\[
\sigma(T_c)=\sigma_{ap}(T_c)=\Phi(D_{s_0}),\qquad
\sigma_p(T_c)=\Phi(D^-_{s_0}),\qquad
\rho(T_c)=\norm{\Phi}_{T_{s_0}}.
\]
\end{thm}

\begin{proof}
\emph{Step 1 (Point and approximate point spectrum).}
For $|\xi|_p<s_0$, Lemma~\ref{lem:phi}(5) gives
$T_c e_p(\xi x)=\Phi(\xi)e_p(\xi x)$ with $e_p(\xi x)\in T_R\setminus\{0\}$, so
$\Phi(D^-_{s_0})\subseteq\sigma_p(T_c)\subseteq\sigma_{ap}(T_c)$. If
$s_0\in|\Cp^\times|$ and $|\xi|_p=s_0$ (otherwise $D_{s_0}=D^-_{s_0}$ and this
case is vacuous), take the normalized truncations $f_M=\sum_{n=0}^M\xi^n x^n/n!$
($M=p^L-1$) from Theorem~\ref{thm:partial}. For any polynomial $P(X)$,
$P(X)-P(\xi)$ is divisible by $X-\xi$, so
$\norm{(P(\partial_x)-P(\xi)I)f_M}_R\to0$ as $L\to\infty$. Since partial sums
of $\sum_k c_k\partial^{[k]}$ converge to $T_c$ in operator norm and their
symbols converge to $\Phi$ in $T_{s_0}$ by Lemma~\ref{lem:phi}(2), we obtain
$\norm{(T_c-\Phi(\xi)I)f_M}_R\to0$, proving
$\Phi(D_{s_0})\subseteq\sigma_{ap}(T_c)\subseteq\sigma(T_c)$.

\emph{Step 2 (Factorization and the reverse inclusions).}
For $s_0<r<s$, every $g=\sum g_k\xi^k\in T_r$ lifts to
$g(\partial_x)=\sum g_k k!\partial^{[k]}\in\calD_R$, since
\[
 C_r:=\sup_{k\ge0}|k!|_p(Rr)^{-k}<\infty,\qquad
 \norm{g(\partial_x)}\le C_r\norm{g}_{T_r}.
\]
Indeed the $k$-th roots of the factors defining $C_r$ tend to $s_0/r<1$.
This lift is a unital algebra homomorphism by Lemma~\ref{lem:phi}.
For constant $\Phi$ the assertions are immediate. Otherwise take any
$z\in\Cp$ and $r\in|\Cp^\times|$ with $s_0<r<s$. By Weierstrass
preparation on $D_r$ \cite[\S5.2.2]{BGR} and algebraic closedness,
\[
 \Phi-z=U\prod_{i=1}^d(\xi-\beta_i),\qquad U\in T_r^\times,
 \qquad \beta_i\in D_r.
\]
Lifting both $U$ and $U^{-1}$ gives an invertible factor in
\[
 T_c-zI=U(\partial_x)\prod_{i=1}^d(\partial_x-\beta_i I).
\]
The factors commute, so a product of injective factors is injective. If
$z\notin\Phi(D^-_{s_0})$, all $|\beta_i|_p\ge s_0$, so every factor is
injective by Theorem~\ref{thm:partial}. If $z\notin\Phi(D_{s_0})$, all
$|\beta_i|_p>s_0$, so every factor is invertible. This proves the
remaining inclusions without any compactness assumption on $D_{s_0}$.

\emph{Step 3 (Power-growth radius).}
Applying the lift from Step~2 to $g=\Phi^n$ gives
$\norm{T_c^n}\le C_r\norm{\Phi^n}_{T_r}=C_r\norm{\Phi}_{T_r}^n$, so
$\rho(T_c)\le\norm{\Phi}_{T_r}$. Letting $r\downarrow s_0$ yields
$\rho(T_c)\le\norm{\Phi}_{T_{s_0}}$: here overconvergence is used, since
$\Phi=\sum_k\phi_k\xi^k\in T_s$ implies that for every $\varepsilon>0$ there is $K$ with
$|\phi_k|_p s^k\le\varepsilon$ for $k>K$, whence
$\norm{\Phi}_{T_r}\le\max\{\varepsilon,\|\Phi\|_{T_{s_0}}(r/s_0)^K\}$ and
$\limsup_{r\downarrow s_0}\norm{\Phi}_{T_r}\le\norm{\Phi}_{T_{s_0}}$; the
reverse inequality is immediate from $|\phi_k|_p r^k\ge|\phi_k|_p s_0^k$.
Conversely, Lemma~\ref{lem:phi}(1)--(2) and multiplicativity of the Gauss norm
give
$\norm{\Phi}_{T_{s_0}}^n=\norm{\Phi^n}_{T_{s_0}}=\norm{\Phi(T_c^n)}_{T_{s_0}}
\le\norm{T_c^n}$, so $\rho(T_c)\ge\norm{\Phi}_{T_{s_0}}$.
\end{proof}

\begin{cor}[Strict-radius exponentials and their spectra]\label{cor:strict}
Let $\nu\in K$, $|h|_p<R$, $b:=|h|_p/R$ and $s_0:=r_p/R$. The logarithm
$\mathcal A_{\nu,h}:=\operatorname{Log}_p\Theta_h^\nu$ converges in $\calD_R$.
Its symbol $g(\xi):=\operatorname{Log}_p L_\nu(-h\xi)$ satisfies
\[
\rho(\mathcal A_{\nu,h})=\norm{g}_{T_{s_0}}\le b r_p<r_p,
\]
\[
\sigma(\Theta_h^\nu)=L_\nu(-hD_{s_0}),\qquad
\sigma(\mathcal A_{\nu,h})=g(D_{s_0}).
\]
For every $\alpha\in\OO$, the moment interpolation of
\eqref{eq:theta-interp} below satisfies
\begin{equation}\label{eq:flow-spectrum}
\begin{aligned}
\Theta_h^{\nu^{*\alpha}}&=\exp(\alpha\mathcal A_{\nu,h})\quad\text{in }\calD_R,\\
\sigma(\Theta_h^{\nu^{*\alpha}})&=\sigma_{ap}(\Theta_h^{\nu^{*\alpha}})
=\{e_p(\alpha g(\xi)):\xi\in D_{s_0}\}.
\end{aligned}
\end{equation}
The operator exponential continues the family analytically in $\alpha$
whenever $|\alpha|_p\rho(\mathcal A_{\nu,h})<r_p$. If
$\rho(\mathcal A_{\nu,h})=0$, this continuation is the constant identity
on $\Cp$.
\end{cor}

\begin{proof}
For $h=0$ all claims are trivial ($\Theta_0^\nu=I$, $\mathcal A_{\nu,0}=0$).
Assume $0<|h|_p<R$. By Lemma~\ref{lem:laplace}(2), $\Theta_h^\nu\in\calD_R$
satisfies $\norm{\Theta_h^\nu-I}\le b<1$, so
$\mathcal A_{\nu,h}=\operatorname{Log}_p\Theta_h^\nu
=\sum_{n\ge1}\frac{(-1)^{n+1}}{n}(\Theta_h^\nu-I)^n$ converges in $\calD_R$.
For $s_0<s<r_p/|h|_p$, Lemma~\ref{lem:ep} in $T_s$ gives
$\norm{e_p(-h\xi)-1}_{T_s}=|h|_p s$. Since $A_\nu\in 1+T\OO[[T]]$,
$\norm{L_\nu(-h\xi)-1}_{T_s}\le |h|_p s<r_p$, so the logarithm is
isometric here and $\norm{g}_{T_s}\le |h|_p s$. Continuity and
multiplicativity of $\Phi$ give
$\Phi(\mathcal A_{\nu,h})(\xi)=\operatorname{Log}_p L_\nu(-h\xi)$.
Theorem~\ref{thm:spectralmap} immediately yields both spectra and
\[
\rho(\mathcal A_{\nu,h})=\norm{\operatorname{Log}_p L_\nu(-h\xi)}_{T_{s_0}}
=\norm{L_\nu(-h\xi)-1}_{T_{s_0}}\le |h|_p s_0=b r_p<r_p.
\]
Theorem~\ref{thm:exp} gives the stated convergence domain. If
$\rho(\mathcal A_{\nu,h})=0$, then $g=0$ and injectivity of $\Phi$ gives
$\mathcal A_{\nu,h}=0$.

For $\alpha\in\OO$, the bound $\norm{g}_{T_s}\le |h|_p s<r_p$ shows that
$e_p(\alpha g)\in T_s$. Its restriction to $D_{s_0}$ is the symbol of the
operator exponential, by continuity of $\Phi$. To identify its coefficients,
use the formal identity
\begin{equation}\label{eq:formal-flow-symbol}
\sum_{k\ge0}m_k(\nu^{*\alpha})\frac{w^k}{k!}
=A_\nu(e^w-1)^\alpha
=\exp\!\big(\alpha\log A_\nu(e^w-1)\big).
\end{equation}
Indeed, expanding $(e^w-1)^j$ by the Stirling numbers gives exactly
\eqref{eq:mom} below. Substituting $w=-h\xi$ identifies the divided-derivative
coefficients of the exponential with those in \eqref{eq:theta-interp}.
Theorem~\ref{thm:spectralmap} applied to the overconvergent symbol
$e_p(\alpha g)$ now yields \eqref{eq:flow-spectrum}.
\end{proof}

\begin{cor}[Fermionic flow $\mu_{-1}$]\label{cor:fermion}
For the fermionic measure $\mu_{-1}\in K$ of \cite{SH2}, one has
$A_{\mu_{-1}}(T)=1/(1+T/2)$ and $L_{\mu_{-1}}(w)=2/(1+e_p(w))$. Its cumulants
$\kappa_k(\mu_{-1})$ (defined in Lemma~\ref{lem:moments}) are $p$-adic integers
given by $\kappa_1,\dots,\kappa_6=(-\frac12,-\frac14,0,\frac18,0,-\frac14)$,
and whenever $|h|_p<R$,
\[
\sigma(\Theta_h^{\mu_{-1}})=D\big(1,\,|h|_p r_p/R\big).
\]
\end{cor}

\begin{proof}
Expanding $\log A_{\mu_{-1}}(T)=\sum_{j\ge1}\frac{(-1)^j}{j 2^j}T^j$ and
substituting into $\kappa_k=\sum_{j=1}^k S(k,j)j![T^j]\log A_{\mu_{-1}}(T)$
(or equivalently extracting $[w^k/k!]\log(2/(1+e^w))$) yields the six displayed
rational values, all in $\Zp$ since $p$ is odd. For the spectrum, the case
$h=0$ is trivial. For $0<|h|_p<R$, put $r:=|h|_p r_p/R<r_p$. By
Corollary~\ref{cor:strict}, $\sigma(\Theta_h^{\mu_{-1}})=L_{\mu_{-1}}(-hD_{r_p/R})$.
For any $\xi\in D_{r_p/R}$, $|-h\xi|_p\le r<r_p$, so Lemma~\ref{lem:ep} and
$|2|_p=1$ give
\[
|L_{\mu_{-1}}(-h\xi)-1|_p=\left|\frac{1-e_p(-h\xi)}{1+e_p(-h\xi)}\right|_p
=|h\xi|_p\le r,
\]
proving $\sigma(\Theta_h^{\mu_{-1}})\subseteq D(1,r)$. Conversely, for any
$c\in\Cp$ with $|c|_p\le r<r_p<1$, we have $|1+c|_p=1$ and
$|2c/(1+c)|_p=|c|_p\le r<r_p$. Hence
$w:=\operatorname{Log}_p\!\big(1-\frac{2c}{1+c}\big)
=\operatorname{Log}_p\!\big(\frac{1-c}{1+c}\big)$
converges and satisfies $|w|_p=|c|_p\le r$ by Lemma~\ref{lem:ep}(iii). Setting
$\xi:=-w/h\in D_{r_p/R}$ yields $e_p(-h\xi)=\frac{1-c}{1+c}$ and therefore
$L_{\mu_{-1}}(-h\xi)=2/(1+e_p(-h\xi))=1+c$. Thus
$\sigma(\Theta_h^{\mu_{-1}})=D(1,r)$.
\end{proof}

\subsection{Rigid-analytic orbits up to the critical translation radius}

For a Banach space $E$ over $\Cp$, write $E\langle\alpha\rangle$ for the Banach
space of formal series $\sum_{m\ge0}e_m\alpha^m$ with $e_m\in E$ and
$\norm{e_m}_E\to0$, endowed with the Gauss norm
$\norm{\sum e_m\alpha^m}_{E\langle\alpha\rangle}:=\max_m\norm{e_m}_E$.
Membership in $E\langle\alpha\rangle$ expresses global rigid analyticity on the
closed unit disc $\OO=D_1$: a single restricted power series defines the orbit.
When $E=T_R$, $T_R\langle\alpha\rangle$ is a unital commutative non-Archimedean
Banach algebra.

\begin{lem}[Integrality of interpolated moments]\label{lem:moments}
Let $\nu\in K$ and write $A_\nu(T)=1+B(T)$ with $B\in T\OO[[T]]$. Put
$m_0(\nu^{*\alpha}):=1$, and for $k\ge1$ define
\begin{align}
m_k(\nu^{*\alpha})&:=\sum_{j=1}^k S(k,j)\,j!\,[T^j](1+B)^\alpha\label{eq:mom}\\
&=\sum_{j=1}^k S(k,j)\sum_{i=1}^j\frac{j!}{i!}[T^j](B^i)\,
\alpha(\alpha-1)\cdots(\alpha-i+1),\notag
\end{align}
where $S(k,j)$ are the Stirling numbers of the second kind. Then
$m_k(\nu^{*\alpha})\in\alpha\,\OO[\alpha]$ is a polynomial of degree at most $k$
with coefficients in $\OO$ and zero constant term, agreeing with
$\int_{\Zp}y^k\,d\nu^{*\alpha}(y)$ for $\alpha\in\Zp$. Moreover, with
$\kappa_k(\nu):=\left.\frac{d}{d\alpha}\right|_{\alpha=0}m_k(\nu^{*\alpha})$,
\[
\kappa_k(\nu)=\sum_{j=1}^k S(k,j)\,j!\,[T^j]\log(1+B)\in\OO,
\]
and uniformly in $k\ge1$ and $\alpha\in\OO$,
\[
|m_k(\nu^{*\alpha})|_p\le|\alpha|_p,\qquad
\big|m_k(\nu^{*\alpha})-\alpha\kappa_k(\nu)\big|_p\le|\alpha|_p^2.
\]
\end{lem}

\begin{proof}
The identity $y^k=\sum_{j=1}^k S(k,j)j!\binom{y}{j}$ gives the moment
interpretation on $\Zp$. In the second line of \eqref{eq:mom}, every ratio
$j!/i!$ ($1\le i\le j$) is an integer and $[T^j](B^i)\in\OO$, so
$m_k(\nu^{*\alpha})\in\alpha\,\OO[\alpha]$. Formal differentiation at
$\alpha=0$ uses $\left.\frac{d}{d\alpha}\right|_0\alpha(\alpha-1)\cdots(\alpha-i+1)
=(-1)^{i-1}(i-1)!$, producing $\kappa_k(\nu)=\sum_{j=1}^k S(k,j)j![T^j]\log(1+B)\in\OO$.
Because every remaining term of $m_k(\nu^{*\alpha})-\alpha\kappa_k(\nu)$ is
divisible by $\alpha^2$ in $\OO[\alpha]$, both uniform bounds follow.
\end{proof}

\begin{prop}[A sufficient condition for measure interpolation]\label{prop:small-amice}
Let $\nu\in K$ satisfy $A_\nu(T)=1+pC(T)$ with $C(T)\in T\OO[[T]]$. For
every $\alpha\in\OO$, the formal binomial power $A_\nu(T)^\alpha$ is the
Amice transform of a unique measure in $K$, with moments given by
\eqref{eq:mom} for $k\ge1$.
\end{prop}

\begin{proof}
For $i\ge1$, the falling factorial $i!\binom{\alpha}{i}$ belongs to $\OO$, so
\[
v_p\!\left(p^i\binom{\alpha}{i}\right)\ge i-v_p(i!)>0.
\]
Each coefficient of $\sum_{i\ge0}p^i\binom{\alpha}{i}C(T)^i$ is a finite
sum, since $C(0)=0$. The series therefore belongs to $1+T\OO[[T]]$.
Proposition~\ref{prop:K} gives existence and uniqueness, and the Stirling
expansion of $y^k$ gives the stated moments.
\end{proof}

For example, $\nu=(1-p)\delta_0+p\delta_1$ has $A_\nu(T)=1+pT$, so all
parameters in $\OO$ give measures in $K$. In contrast, for $\nu=\delta_1$
and $\bar\alpha\notin\mathbb F_p$, the coefficient $\binom{\alpha}{p}$ has
modulus $p$ (Example~\ref{ex:delta1}), excluding a measure in $K$. In either
case the moment polynomials are defined throughout $\OO$.

For $\alpha\in\OO$ and $|h|_p\le R$, define the interpolated operators and infinitesimal linear
generator by
\begin{equation}\label{eq:theta-interp}
\Theta_h^{\nu^{*\alpha}}f:=\sum_{k\ge0}(-h)^k m_k(\nu^{*\alpha})\,\partial^{[k]}f,
\qquad
A_{\nu,h}f:=\sum_{k\ge1}(-h)^k\kappa_k(\nu)\,\partial^{[k]}f.
\end{equation}
For $\alpha=1$, Lemma~\ref{lem:laplace}(1) shows that $\Theta_h^{\nu^{*1}}=\Theta_h^\nu$.
For $|h|_p<R$, differentiating \eqref{eq:formal-flow-symbol} at $\alpha=0$
shows that $A_{\nu,h}$ and $\mathcal A_{\nu,h}$ have the same symbol $g$,
so they coincide. At $|h|_p=R$ the series for $A_{\nu,h}$ still converges
on each vector and defines a bounded operator, as we now show.

\begin{thm}[Isometric actions with rigid-analytic orbits]\label{thm:flow}
Fix $\nu\in K$, $a\in\Cp^\times$ and $h\in\Cp$ with $|h|_p\le R$.
Set $B_a:=\{V\in T_R:\norm{aV}_R<r_p\}$.
For $V\in B_a$ write $F:=e_p(-aV)$.
\begin{enumerate}
\item[(1)] For every $f\in T_R$, the orbit
$\alpha\mapsto\Theta_h^{\nu^{*\alpha}}f$ belongs to $T_R\langle\alpha\rangle$
with derivative $A_{\nu,h}f$ at $\alpha=0$, where $\norm{A_{\nu,h}}_{L(T_R)}\le|h|_p/R\le1$.
The operators $\Theta_h^{\nu^{*\alpha}}$ define an action of $(\OO,+)$ by
linear isometries of $T_R$. When $|h|_p<R$, the operator map
$\alpha\mapsto\Theta_h^{\nu^{*\alpha}}$ also belongs to $\calD_R\langle\alpha\rangle$.
\item[(2)] For every $V\in B_a$, the potential orbit
\[
D_{\nu^{*\alpha}}V:=-a^{-1}\operatorname{Log}_p\!\big(\Theta_h^{\nu^{*\alpha}}F\big)
\]
belongs to $T_R\langle\alpha\rangle$. The maps $D_{\nu^{*\alpha}}$
define an isometric action of $(\OO,+)$ on $B_a$: for all $V,W\in B_a$
and $\alpha,\beta\in\OO$,
\[
\begin{gathered}
D_{\nu^{*\alpha}}\circ D_{\nu^{*\beta}}=D_{\nu^{*(\alpha+\beta)}},
\\
\norm{D_{\nu^{*\alpha}}V-D_{\nu^{*\alpha}}W}_R=\norm{V-W}_R.
\end{gathered}
\]
\item[(3)] Suppressing the dependence on $a$ and $h$, write the generating
vector field as
\begin{equation}\label{eq:Lnu}
\beta_\nu V:=-a^{-1}F^{-1}A_{\nu,h}F
=-a^{-1}F^{-1}\sum_{k\ge1}(-h)^k\kappa_k(\nu)\,\partial^{[k]}F.
\end{equation}
Each orbit satisfies the differential equation
\[
\frac{d}{d\alpha}D_{\nu^{*\alpha}}V=\beta_\nu(D_{\nu^{*\alpha}}V)
\]
and the remainder estimate
\begin{equation}\label{eq:rate}
\norm{D_{\nu^{*\alpha}}V-V-\alpha \beta_\nu V}_R\le\norm{V}_R\,|\alpha|_p^2
\qquad(\alpha\in\OO).
\end{equation}
The constant $1$ and exponent $2$ are optimal uniformly over the
admissible choices of the data.
\end{enumerate}
\end{thm}

\begin{proof}
(1) For $f=\sum_{n\ge0}a_nx^n\in T_R$, put
$\varepsilon_k(f):=\sup_{n\ge k}|a_n|_p R^n\to0$; then
$R^k\norm{\partial^{[k]}f}_R\le\varepsilon_k(f)$. Set $b:=|h|_p/R\le1$. By
Lemma~\ref{lem:moments}, every polynomial $m_k(\nu^{*\alpha})$ has Gauss norm
at most $1$ in $\Cp\langle\alpha\rangle$, so the $k$-th term of
\eqref{eq:theta-interp} has norm at most $b^k\varepsilon_k(f)\to0$ in
$T_R\langle\alpha\rangle$, even when $b=1$. Hence
$\Theta_h^{\nu^{*\bullet}}f\in T_R\langle\alpha\rangle$ with
$\norm{\Theta_h^{\nu^{*\bullet}}f}_{T_R\langle\alpha\rangle}\le\norm{f}_R$.
Extracting the coefficient of $\alpha$ gives $A_{\nu,h}f$, with
$\norm{A_{\nu,h}}\le b$. When $b<1$, the uniform operator bound
$\norm{(-h)^k m_k(\nu^{*\bullet})\partial^{[k]}}_{\calD_R\langle\alpha\rangle}\le b^k\to0$
gives $\Theta_h^{\nu^{*\bullet}}\in\calD_R\langle\alpha\rangle$.

At nonnegative integers $\alpha,\beta\in\NN$, ordinary convolution gives
\[
m_k(\nu^{*(\alpha+\beta)})=\sum_{i+j=k}\binom{k}{i}m_i(\nu^{*\alpha})m_j(\nu^{*\beta}),
\]
and both sides are polynomials in $\alpha,\beta$. Applying the polynomial
identity principle in each variable shows that the equality holds in
$\OO[\alpha,\beta]$. Substitution into the formula for the action on $x^n$,
using $\binom{n}{i+j}\binom{i+j}{i}=\binom{n}{i}\binom{n-i}{j}$, gives the
group law on polynomials. By density and continuity we obtain
$\Theta_h^{\nu^{*\alpha}}\Theta_h^{\nu^{*\beta}}=\Theta_h^{\nu^{*(\alpha+\beta)}}$
and $\Theta_h^{\nu^{*0}}=I$ on $T_R$ for all $\alpha,\beta\in\OO$. Since both
$\Theta_h^{\nu^{*\alpha}}$ and its inverse $\Theta_h^{\nu^{*(-\alpha)}}$ are
contractions,
\[
\norm{f}_R=\norm{\Theta_h^{\nu^{*(-\alpha)}}\Theta_h^{\nu^{*\alpha}}f}_R
\le\norm{\Theta_h^{\nu^{*\alpha}}f}_R\le\norm{f}_R,
\]
proving isometry even at the endpoint $b=1$.

(2) Because $m_0(\nu^{*\alpha})=1$ and $\partial^{[k]}1=0$ for $k\ge1$, we have
$\Theta_h^{\nu^{*\alpha}}(1)=1$ identically in $T_R\langle\alpha\rangle$.
Therefore, in the commutative Banach algebra $\mathcal A=T_R\langle\alpha\rangle$,
\begin{equation}\label{eq:endpoint-trick}
\norm{\Theta_h^{\nu^{*\bullet}}F-1}_{T_R\langle\alpha\rangle}
=\norm{\Theta_h^{\nu^{*\bullet}}(F-1)}_{T_R\langle\alpha\rangle}
\le\norm{F-1}_R=\norm{aV}_R<r_p,
\end{equation}
using Lemma~\ref{lem:ep}(iii) for the equality $\norm{F-1}_R=\norm{aV}_R$.
Hence $\operatorname{Log}_p(\Theta_h^{\nu^{*\bullet}}F)$ converges in
$T_R\langle\alpha\rangle$ for all $|h|_p\le R$, proving that
$D_{\nu^{*\bullet}}V\in T_R\langle\alpha\rangle$ with Gauss norm at most
$\norm{V}_R$. Each weight operator fixes $1$ and is a surjective isometry,
so it preserves the open ball of radius $r_p$ about $1$ in $T_R$.
By Lemma~\ref{lem:ep}(ii)--(iii), the map $V\mapsto e_p(-aV)$ takes $B_a$
bijectively onto this ball and scales distances by $|a|_p$. Conjugating
the action by this bijection gives the asserted isometric action on $B_a$.

(3) Writing $\Theta_h^{\nu^{*\alpha}}F=F\big(1+\alpha F^{-1}A_{\nu,h}F+O(\alpha^2)\big)$
in $T_R\langle\alpha\rangle$ and taking $-a^{-1}\operatorname{Log}_p$ extracts
the coefficient of $\alpha$ as $\beta_\nu V=-a^{-1}F^{-1}A_{\nu,h}F$. Since the
full power series $D_{\nu^{*\bullet}}V=\sum_{m\ge0}W_m\alpha^m$ has
Gauss norm $\max_m\norm{W_m}_R\le\norm{V}_R$ by \eqref{eq:endpoint-trick},
every coefficient $W_m$ ($m\ge2$) satisfies $\norm{W_m}_R\le\norm{V}_R$, which
immediately yields \eqref{eq:rate}. Differentiating the group law
$D_{\nu^{*(\alpha+\beta)}}V=D_{\nu^{*\beta}}(D_{\nu^{*\alpha}}V)$
at $\beta=0$ gives $\frac{d}{d\alpha}D_{\nu^{*\alpha}}V=\beta_\nu(D_{\nu^{*\alpha}}V)$.

For sharpness, take $R=|h|_p=1$, $\nu=\delta_1$ and $V(x)=sx^2$ with
$0<|as|_p<r_p$. The moment polynomials are $m_k(\delta_1^{*\alpha})=\alpha^k$,
as is seen first at nonnegative integers. Thus the weight operator translates
$x$ to $x-\alpha h$. Translation commutes with the exponential and logarithm
on their respective small balls, so
\[
D_{\delta_1^{*\alpha}}V=s(x-\alpha h)^2,\qquad
\beta_{\delta_1}V=-2shx.
\]
The remainder is $s\alpha^2h^2$, of norm $\norm{V}_R|\alpha|_p^2$.
Equality at $\alpha=1$ proves optimality of the constant; letting nonzero
$\alpha$ tend to $0$ rules out any larger exponent with a fixed constant.
\end{proof}

\begin{rem}[What ``$\nu^{*\alpha}$'' means for $\alpha\notin\Zp$]\label{rem:interp}
For $\alpha\in\OO\setminus\Zp$, the notation $\Theta_h^{\nu^{*\alpha}}$
refers to the moment interpolation in \eqref{eq:theta-interp}. If
$A_\nu(T)^\alpha\in1+T\OO[[T]]$, the corresponding
measure has exactly these moments by \eqref{eq:mom}, so the two descriptions
agree.
\end{rem}

\begin{rem}[Why the endpoint $|h|_p=R$ is topologically different]\label{rem:boundary}
Theorem~\ref{thm:flow} shows that at $|h|_p=R$ neither isometry nor global
analyticity of the orbits in $T_R\langle\alpha\rangle$ is lost. What changes at
the endpoint is \emph{operator-norm} convergence. For $\nu=\delta_1$ and
$|h|_p=R$, $\Theta_h^{\delta_1^{*\alpha}}f(x)=f(x-\alpha h)$ has $\alpha^k$-coefficient
$(-h)^k\partial^{[k]}$, whose operator norm is $1$ for every $k\ge0$.
Consequently: (a) $\Theta_h^{\delta_1}\notin\calD_R$; (b) each orbit lies in
$T_R\langle\alpha\rangle$, but $\alpha\mapsto\Theta_h^{\delta_1^{*\alpha}}$
does not lie in $L(T_R)\langle\alpha\rangle$; and (c) the orbit derivative at
$\alpha=0$ is the bounded operator $A_{\delta_1,h}=-h\partial_x$, yet its
operator-norm exponential $\exp(-\alpha h\partial_x)$ diverges at $\alpha=1$ by
Theorem~\ref{thm:exp} (since $\rho(-h\partial_x)=r_p$). A bounded infinitesimal
generator on orbits does not imply a norm-convergent exponential on the closed
unit disc.
This example does not preclude local analyticity in the operator norm;
indeed Theorem~\ref{thm:endpoint} gives it for every measure in $K$.
\end{rem}

\subsection{A first-moment criterion for norm convergence}
\begin{thm}[First-moment criterion]\label{thm:endpoint}
Under the hypotheses of Theorem~\ref{thm:flow}, write
$U_\alpha=\Theta_h^{\nu^{*\alpha}}$, $A=A_{\nu,h}$ and
$u_1=|m_1(\nu)|_p$. Then $\rho(A)\le r_p$, the family $U$ is locally
analytic in operator norm, and the following conditions are equivalent:
\begin{enumerate}
\item[(1)] $U_\bullet\in L(T_R)\langle\alpha\rangle$;
\item[(2)] $\rho(A)<r_p$;
\item[(3)] $|h|_p u_1<R$.
\end{enumerate}
In this case $U_\alpha=\exp(\alpha A)$ in operator norm throughout $\OO$.
\end{thm}
\begin{proof}
Define $C_n f=[\alpha^n]U_\alpha f$. The Gauss norm estimate in the proof
of Theorem~\ref{thm:flow} gives $\norm{C_n}\le1$. Differentiating
$U_{\alpha+t}f=U_\alpha U_t f$ at $t=0$ and comparing coefficients gives
$(n+1)C_{n+1}=C_n A$. Coefficient comparison is valid first on polynomials,
where the orbits are polynomials in $\alpha$, and then by density.
Thus $C_n=A^n/n!$ and $\norm{A^n}\le|n!|_p$, so $\rho(A)\le r_p$.
For $|t|_p<1$ the expansion $U_{\alpha+t}=U_\alpha\sum_{n\ge0}C_nt^n$
converges in operator norm. Any global restricted series must have
coefficients $C_n$, by applying it to each vector and using uniqueness of
power series. Thus (1) means $\norm{A^n/n!}\to0$, equivalent to (2) by
Theorem~\ref{thm:exp}.

Put $b=|h|_p/R$. We claim that for $n\ge1$,
\begin{equation}\label{eq:firstmoment}
 (bu_1)^n\le\norm{C_n}\le b^n\max\{p^{-\lfloor n/(2p)\rfloor},u_1^{n/2}\}.
\end{equation}
In \eqref{eq:mom} write $B=A_\nu-1$, so $[T]B=m_1(\nu)$. For $k=n$
only $i=j=n$ contributes to the coefficient of $\alpha^n$, which is
$m_1(\nu)^n$. Taking the constant term of $C_n(x^n)$ gives the lower bound.

For arbitrary $k$ the contributing indices satisfy $k\ge j\ge i\ge n$.
If $j-i\ge i/2$, at least $\lfloor i/(2p)\rfloor$ factors in
$(i+1)\cdots j$ are divisible by $p$. Otherwise each monomial contributing
to $[T^j]B^i$ uses at least $2i-j>i/2$ linear factors, since $B(0)=0$.
Its modulus is at most $u_1^{i/2}$. All remaining scalar factors in the
coefficient expansion are integral. Multiplying by the norm
$b^k$ of $(-h)^k\partial^{[k]}$ and using the ultrametric inequality
on polynomials gives the upper bound in \eqref{eq:firstmoment}, which
extends by density. Since $b,u_1\le1$, the bounds prove (1)$\iff$(3).
\end{proof}

\begin{ex}[A norm-convergent action outside $\calD_R$]
Let $|h|_p=R$ and $\nu=(\delta_1+\delta_{-1})/2$. The first moment vanishes,
so the action is a norm-convergent exponential on $\OO$. Yet $U_1\notin\calD_R$:
the constant term of $U_1(x^{2k})$ is $h^{2k}$ and $|h^{2k}|_pR^{-2k}=1$.
Thus convergence in the time parameter does not imply norm convergence of
the divided-derivative expansion in the space variable. This also shows why
one cannot deduce Theorem~\ref{thm:endpoint} simply by applying the
symbol calculus at the critical radius.
\end{ex}

\subsection{When is the potential flow linear? The Dirac criterion}

The Cole--Hopf coordinate $F=e_p(-aV)$ linearizes the flow on weights, not
necessarily on potentials. We say that a map on $B_a$ is \emph{linear} if it is
the restriction of a bounded $\Cp$-linear operator on $T_R$.

\begin{thm}[Dirac criterion]\label{thm:dirac}
Fix $\nu\in K$, $a\in\Cp^\times$ and $h\in\Cp$ with $0<|h|_p\le R$.
The following conditions are equivalent:
\begin{enumerate}
\item[(1)] $D_{\nu}$ is linear on $B_a$;
\item[(2)] $\Theta_h^\nu$ is a unital algebra homomorphism on $T_R$;
\item[(3)] $\nu=\delta_y$ for some $y\in\Zp$;
\item[(4)] there exists $y\in\Zp$ such that
$D_{\nu^{*\alpha}}V(x)=V(x-\alpha hy)$ for all $V\in B_a$ and $\alpha\in\OO$;
\item[(5)] the generating vector field $\beta_\nu$ is linear on $B_a$;
\item[(6)] $\kappa_k(\nu)=0$ for every $k\ge2$.
\end{enumerate}
Moreover, there exists a bounded linear operator $\mathcal B\in L(T_R)$ such
that $D_{\nu^{*\alpha}}=\exp(\alpha\mathcal B)$ on $B_a$ with
operator-norm convergence for every $\alpha\in\OO$ if and only if
$\nu=\delta_y$ with $|hy|_p<R$; in that case $\mathcal B=-hy\partial_x$.
\end{thm}

\begin{proof}
Write $P:=\Theta_h^\nu$. Fix $f\in T_R$ and take a scalar $s\in\Cp$ small
enough that $sf\in B_a$. Expanding $D_{\nu}(sf)=-a^{-1}\operatorname{Log}_p(P(e_p(-asf)))$
in powers of $s$ gives
\begin{equation}\label{eq:variance}
D_{\nu}(sf)=sPf-\frac{as^2}{2}\big(P(f^2)-(Pf)^2\big)+O(|s|_p^3).
\end{equation}
$(1)\Rightarrow(2)$: If $D_{\nu}$ is linear on $B_a$, the quadratic
coefficient vanishes for every $f\in T_R$, so $P(f^2)=(Pf)^2$. Polarization
(since $|2|_p=1$) gives $P(fg)=(Pf)(Pg)$, and $P(1)=1$ by normalization.

$(2)\Rightarrow(3)$: Put $y_0:=\int_{\Zp}y\,d\nu(y)$. Evaluating
$P(x^k)=(Px)^k$ at $x=0$ yields $(-h)^k\int_{\Zp}y^k\,d\nu(y)=(-h)^k y_0^k$ for
every $k\ge0$. Since $h\ne0$, $\nu$ agrees on polynomials with evaluation at
$y_0$. By Mahler density of polynomials in $C(\Zp,\Cp)$ and continuity of
multiplication, $\nu$ is multiplicative on $C(\Zp,\Cp)$. For every $n\ge1$,
the characteristic functions of the residue classes modulo $p^n$ are pairwise
orthogonal idempotents summing to $1$; hence under $\nu$ exactly one has value
$1$ and the rest have value $0$. These selected residue classes are nested as
$n$ increases and therefore determine a unique $y\in\Zp$. Locally constant
functions are dense in $C(\Zp,\Cp)$, so $\nu=\delta_y$. The argument also
shows that $y_0\in\Zp$.

$(3)\Rightarrow(4)$: For $\nu=\delta_y$, $m_k(\delta_y^{*\alpha})=(\alpha y)^k$
by polynomial identity from $\alpha\in\NN$, so
$\Theta_h^{\delta_y^{*\alpha}}f(x)=f(x-\alpha hy)$ on weights and hence
$D_{\delta_y^{*\alpha}}V(x)=V(x-\alpha hy)$ on potentials.

$(4)\Rightarrow(1)$ and $(4)\Rightarrow(5)$: Translation is bounded linear on
$T_R$, and differentiating $V(x-\alpha hy)$ at $\alpha=0$ gives the linear
vector field $\beta_\nu V=-hy V'$.

$(5)\Rightarrow(6)$: If $\beta_\nu$ is linear on $B_a$, expanding \eqref{eq:Lnu} at
$sf$ yields
\[
\beta_\nu(sf)=sA_{\nu,h}f-\frac{as^2}{2}\big(A_{\nu,h}(f^2)-2f\,A_{\nu,h}f\big)+O(|s|_p^3).
\]
Vanishing of the quadratic term and polarization make $A_{\nu,h}$ a continuous
derivation on $T_R$. Since $A_{\nu,h}(x)=-h\kappa_1(\nu)$, the derivation rule
on polynomials and density give $A_{\nu,h}=-h\kappa_1(\nu)\partial_x$. Applying
both sides to $x^k$ and evaluating at $0$ gives $(-h)^k\kappa_k(\nu)=0$
for $k\ge2$. Since $h\ne0$, this proves (6).

$(6)\Rightarrow(3)$: In $\Cp[[w]]$, the formal moment and cumulant series satisfy
\[
\sum_{k\ge0}m_k(\nu)\frac{w^k}{k!}=A_\nu(e^w-1)
=\exp\!\left(\sum_{k\ge1}\kappa_k(\nu)\frac{w^k}{k!}\right)
=\exp(\kappa_1(\nu)w).
\]
Thus $m_k(\nu)=\kappa_1(\nu)^k$ for all $k\ge0$, and the idempotent
argument in $(2)\Rightarrow(3)$ gives $\nu=\delta_y$ for some $y\in\Zp$.

Finally, suppose $D_{\nu^{*\alpha}}$ agrees on $B_a$ with the
operator-norm convergent series $\exp(\alpha\mathcal B)$ for each $\alpha\in\OO$.
Setting $\alpha=1$ makes $D_{\nu}$ linear,
so $\nu=\delta_y$ for some $y\in\Zp$. Differentiating at $\alpha=0$ gives
$\mathcal B V=-hy\partial_x V$ on $B_a$, and scaling extends this to
$\mathcal B=-hy\partial_x$ on $T_R$. By Theorem~\ref{thm:exp} and
Theorem~\ref{thm:partial}, $\exp(\alpha\mathcal B)$ converges in operator norm
for all $\alpha\in\OO$ if and only if
$\rho(\mathcal B)=|hy|_p r_p/R<r_p$, i.e.\ $|hy|_p<R$. Conversely, when
$|hy|_p<R$, Taylor's formula on polynomials and density identify
$\exp(-\alpha hy\partial_x)$ with translation by $-\alpha hy$.
\end{proof}

\begin{ex}[Small-$h$ expansion and the symmetric step]\label{ex:symmetric}
For fixed $V\in B_a$, letting $h\to0$ and substituting
$F'/F=-aV'$ and $F''/F=-aV''+a^2(V')^2$ into \eqref{eq:Lnu} gives
\begin{equation}\label{eq:beta-expand}
\beta_\nu V=-h\kappa_1(\nu)V'+\frac{h^2\kappa_2(\nu)}{2}\big(V''-a(V')^2\big)
+O(|h|_p^3)
\end{equation}
in $T_R$, with the tail bound following from \eqref{eq:theta-interp} and
$|\kappa_k(\nu)|_p\le1$. For the symmetric two-point measure
$\nu=\frac12(\delta_1+\delta_{-1})\in K$, we have
$L_\nu(w)=\cosh_p(w)$, so $\kappa_1=0$, $\kappa_2=1$, all odd cumulants vanish,
and the remainder after order $h^2$ is $O(|h|_p^4)$. For any $\nu\in K$ and
$V(x)=sx$ with $|as|_p R<r_p$, we have
$\partial^{[k]}F=(-as)^k F/k!$. Hence \eqref{eq:Lnu} gives
$\beta_\nu(sx)=-a^{-1}\operatorname{Log}_p L_\nu(ash)$, since $|ash|_p<r_p$.
For the symmetric step this becomes
\[
\beta_\nu(sx)=-a^{-1}\operatorname{Log}_p\!\left(\frac{e_p(ash)+e_p(-ash)}{2}\right)
=-\tfrac12 a h^2 s^2+O(|s|_p^4),
\]
exhibiting directly the quadratic nonlinearity in $s$ whenever $h\ne0$.
\end{ex}

\begin{ex}[A non-Dirac measure with zero second cumulant]\label{ex:zerocumulant}
The term involving $\kappa_2$ in \eqref{eq:beta-expand} is the first
\emph{possible} nonlinear contribution. For example, consider
\[
\nu=3\delta_1-3\delta_2+\delta_3\in K,\qquad A_\nu(T)=1+T^3.
\]
Here $m_1=m_2=0$ and $m_3=6$, so $\kappa_1=\kappa_2=0$ but $\kappa_3=6$.
For fixed $h$ with $0<|h|_p\le R$ and the linear potential $V(x)=sx$ with
$|as|_pR<r_p$, we obtain
\[
\beta_\nu(sx)=-a^{-1}\operatorname{Log}_p\!\left(1+(e_p(ash)-1)^3\right)
=-a^2h^3s^3+O(|s|_p^4).
\]
Thus the vector field is nonlinear even though the entire $h^2$ term vanishes.
\end{ex}

\begin{rem}[Linearization at the zero potential]\label{rem:vectorfield}
The parameter $\alpha$ indexes the action, whereas $V$ is the variable
on which it acts. Differentiating the action in $\alpha$ at $0$ gives
$\beta_\nu$. In contrast, linearizing in $V$ at $0$ gives
\[
\mathrm d(D_{\nu^{*\alpha}})_0=\Theta_h^{\nu^{*\alpha}},\qquad
\mathrm d(\beta_\nu)_0=A_{\nu,h}.
\]
Indeed, the expansion \eqref{eq:variance} applies with $P$ replaced by any
$\Theta_h^{\nu^{*\alpha}}$, since these operators are linear contractions
fixing $1$. Expanding \eqref{eq:Lnu} gives the second identity. In both
cases the terms beyond first order are $O(\norm{V}_R^2)$ as $V\to0$ by
norm convergence of the exponential and logarithm on a smaller ball.
\end{rem}

\section{Scope and discussion}
\label{sec:disc}

\paragraph{Composition of amplitudes and divisibility of measures.}
Theorem~E of \cite{BD} rules out a bounded, endpoint-independent measure
that composes the free amplitude to itself at every scale. That result
concerns a specific composition law. Theorem~\ref{thmD}, by contrast,
concerns a single contraction on a fixed Banach space: it requires neither a
composition law nor a time parameter. There is a third question, internal to
$K$: does analytic interpolation of an orbit imply divisibility of its
underlying measure? The answer is negative.

For every $\nu\in K$ and every fixed $j\ge1$, the coefficient of $T^j$ in
$A_\nu(T)^{p^L}=(1+B(T))^{p^L}$ tends to $0$ as $L\to\infty$ by the finite
binomial expansion at degree $j$. Uniform boundedness $\norm{\nu^{*p^L}}\le1$
and Mahler density of polynomials therefore imply that
$\nu^{*p^L}\to\delta_0$ \emph{weak-$*$} (against every continuous test function
in $C(\Zp,\Cp)$). This is strictly weaker than norm convergence: for
$\nu=\delta_1$, testing $\delta_{p^L}-\delta_0$ against the Mahler basis
element $\binom{y}{p^L}$ gives $\norm{\delta_{p^L}-\delta_0}=1$ for all $L\ge1$.

A separate uniform estimate shows that $\delta_0$ is the unique element of $K$
admitting $p^L$-th convolution roots in $K$ for all $L\ge1$: if
$A_\nu=(1+C_L)^{p^L}$ with $C_L\in T\OO[[T]]$, then for each fixed $j\ge1$ the
degree-$j$ coefficient of $A_\nu$ has modulus at most
$\max_{1\le i\le j}|\binom{p^L}{i}|_p\to0$ as $L\to\infty$, independently of
$C_L$, forcing $A_\nu=1$. The roots $1+C_L$ may be chosen independently for
each $L$. In contrast, for odd $p$ each element has a unique square root:
existence follows from $1/2\in\Zp$, and uniqueness follows by comparing the
first coefficient at which two candidate roots differ.

\paragraph{Choice of state space.}\label{sec:state}
We equip $T_R$ with the Gauss norm, not with a positive Hermitian form.
Even the real-valued parallelogram law fails: for $f=g=1$ its two sides are
$|2|_p^2=1$ and $4$. Likewise, $\nu(1)=1$ is a normalization, not a
positivity condition. No measure-based adjoint or Born rule is part of this
construction. This is why we compute the spectrum directly rather than
infer it from a self-adjoint realization.

\paragraph{What the comparison shows.}\label{sec:answers}
For (Q1) and (Q4), the decisive distinction is invertibility. The kernel
operators considered here are completely continuous, whereas both the
convergent exponentials and the interpolated translation averages are
invertible. The latter two classes do intersect: for $|h|_p<R$ the entire
weight action is an exponential by Corollary~\ref{cor:strict}. On potentials,
this representation is much more restrictive (Q3): for $h\ne0$ it requires
a Dirac measure and a translation of absolute value strictly less than $R$.

For (Q2), the power-growth radius distinguishes the two branches but not
the finer splittings. The point spectrum distinguishes even the thresholds
at which the closed-disc count has not yet increased. In particular,
knowing the Hermite eigenvalues or the radius alone does not determine the
spectral type of a point on a given sphere. The two-sided resolvent growth is
not visible from the spectrum or its radius, and Theorem~\ref{thmC} shows
that the same geometry persists for every order prime to $p$.

\subsection{Further directions}\label{sec:further}
\begin{enumerate}
\item[(1)] \emph{Decimation.} On symmetric homogeneous polynomials of degree
$D$, the monomials $(x+y)^{D-b}(x-y)^b$ for even $0\le b\le D$ form a
basis. Assigning eigenvalues $p^{2-b}$ diagonally is therefore immediate.
The question is whether the decimation of \cite{BD} induces a compatible
family of such realizations with a natural domain for an unbounded limit
operator (Remark~\ref{rem:rgeigen}).
\item[(2)] \emph{Dependence on the measure.} The definition of $G$ contains
no $\nu$. Is there a relation between its spectral bands and the
scheme-independent Volkenborn datum of \cite[\S7.4]{SH2}? For the flow,
a complementary question is to describe
\[
  \mathcal E_\nu=\{\alpha\in\OO:A_\nu(T)^\alpha\in1+T\OO[[T]]\}.
\]
It contains $\Zp$ and is an additive subgroup by the formal binomial identity
and closure under inversion. Proposition~\ref{prop:small-amice} gives a class
for which $\mathcal E_\nu=\OO$. Which intermediate subgroups occur?
\item[(3)] \emph{The prime $2$.} The step $4$ in the parity recurrence is no
longer a unit. What replaces the oscillator spectrum at $p=2$? Can a different
kernel construction treat the region $R^2\le|\tau|_2\le4R^2$ where neither
series in Lemma~\ref{lem:complement} converges?
\item[(4)] \emph{Strong potentials.} When $u\ge r_p^2$ the Gaussian multiplier
leaves $T_R$. What is the spectrum on the original space without conjugation,
and which weighted spaces contain the formal eigenfunctions?
\item[(5)] \emph{Several variables.} On
$\Cp\langle x_1/R,\dots,x_d/R\rangle$, how do mixed quadratic terms affect
the arithmetic progressions and the multiplicities in the recurrence?
\item[(6)] \emph{Beyond global kernels.} Which distribution kernels or
unbounded generators admit a useful evolution law compatible with the
analytic orbits of Theorem~\ref{thm:flow}?
\item[(7)] \emph{Hierarchical models.} Do tree-indexed field models exhibit
a sequence of spectral splittings analogous to $u_m$? How might such a
sequence relate to the marginal direction $b=2$ in Theorem~D of \cite{BD}?
\end{enumerate}

\appendix

\section{Quantitative two-sided resolvent estimates}
\label{app:check}

Outside the closed arithmetic tube of Theorem~\ref{thm:osc}, Step~3 of its
proof yields an explicit two-sided estimate on the resolvent norm.
Theorem~\ref{thm:radial} below gives the corresponding estimate for every
order prime to $p$; after its proof, Proposition~\ref{prop:resolvent-bound}
records the oscillator case with a direct argument that uses only the
notation of Section~\ref{sec:osc}.

\begin{thm}[Two-sided resolvent growth]\label{thm:radial}
In Theorem~\ref{thm:affine}, let $\mu=c\eta\notin\sigma(H)$,
$t=t(\eta)$, $\delta=W(\tau)-W(t)>0$ and
$d_\mu=\dist(\mu,\sigma(H))$. Put $C=\max(0,\lceil\tau\rceil)$ and
$S_m=\max_{0\le j<m}s_p(j)$. Then $d_\mu=|c|_p p^{-t}$ and
\[
 1\le d_\mu\norm{(H-\mu I)^{-1}}
 \le p^{C_t}\sup_{k\ge0}p^{b_p s_p(mk)-\delta k}.
\]
For $0<\delta\le1$ one has the matching bounds
\begin{equation}\label{eq:matching}
 \frac{p^{-2C-b_pS_m-1-1/m}}{\delta}
 \le d_\mu\norm{(H-\mu I)^{-1}}\le\frac{m p^{C+1}}{\delta}.
\end{equation}
In particular, $\norm{(H-\mu I)^{-1}}\asymp_{p,m,\tau}(d_\mu-\Delta_m)^{-1}$
as $d_\mu\downarrow\Delta_m$.
\end{thm}
\begin{proof}
Every spectral point lies within $\Delta_m$ of some point of $c\Zp$, and
$\dist(\mu,c\Zp)>\Delta_m$. The ultrametric inequality gives the distance formula.
The leading coefficient of $(H-\mu I)^{-1}x^n$ is
$c^{-1}(A+Bn-\eta)^{-1}$ by \eqref{eq:inverse-affine}. Taking the supremum
gives the first lower bound. The upper bound follows from
\eqref{eq:res-affine} and \eqref{eq:inverse-affine}, since $\gamma_m(t)=-\delta$.
When $\delta\le1$, use $p^{b_p s_p(mk)}\le p(mk+1)$ and
$\delta(mk+1)\le m(1+\delta k)\le m p^{\delta k}$.

For the sharper lower bound apply \eqref{eq:inverse-affine} to $x^{mk}$.
Only the term indexed by $k$ contributes to the constant coefficient:
there can be no cancellation. With $U_{k+1}^{(0)}$ as in Step~1,
\begin{align*}
 d_\mu\norm{(H-\mu I)^{-1}}
 &\ge q_m^{-k}|(mk)!|_p\,p^{U_{k+1}^{(0)}-t}\\
 &\ge p^{-2C+b_p s_p(mk)-\delta k}.
\end{align*}
Indeed $C_t\le C$ and $W(t)-t\ge-C$. Take
$L=\lfloor\log_p(1/\delta)\rfloor$ and divide $p^L-1=mk+j$ with
$0\le j<m$. Digitwise complementation yields
$s_p(mk)=L(p-1)-s_p(j)$, while $\delta k\le1/m$ and
$p^L>1/(p\delta)$. This proves \eqref{eq:matching}.

Immediately to the left of $\tau$, the slope of $W$ is $p^{-C}$.
Hence $\delta=p^{-C}(\tau-t)$ there and
$d_\mu-\Delta_m=d_\mu(1-p^{-(\tau-t)})$. This proves the last assertion.
Such depths occur: take nonintegral rationals $t$ increasing to $\tau$
and choose $v_p(\eta)=t$. No nonzero $p$-adic integer has that valuation,
so $t(\eta)=t$.
\end{proof}

The following is Theorem~\ref{thm:radial} with $m=2$, $A=1$, $B=2$; we retain the direct proof because it uses only the notation of Section~\ref{sec:osc}.

\begin{prop}\label{prop:resolvent-bound}
Under the hypotheses of Theorem~\ref{thm:osc}, let $z\in\Cp\setminus\sigma(G)$
so that $t=t(z/\omega)<t_*$ is finite. Put $d_0:=\dist(z/\omega,\Zp)=p^{-t}>0$
and $r:=p^{\gamma(t)}<1$, where $\gamma(t)=v+W(t)-2b_p<0$. Then
\[
\frac{1}{|\omega|_p d_0}
\le\norm{(G-zI)^{-1}}_{L(T_R)}
\le\frac{p^{C_t}}{|\omega|_p d_0}\sup_{k\ge0}p^{b_p s_p(2k)}r^k,
\]
with $C_t$ as in \eqref{eq:block}.
\end{prop}

\begin{proof}
Since $S$ in \eqref{eq:conj} is an isometry,
$\norm{(G-zI)^{-1}}=|\lambda_c|_p^{-1}\norm{(H_c-\mu I)^{-1}}$ where
$\mu=z/\lambda_c=c\eta$. On the finite-dimensional invariant polynomial space
$\Cp[x]_{\le n}$, the operator $(H_c-\mu I)^{-1}$ is upper triangular with
diagonal entries $c^{-1}(2m+1-\eta)^{-1}$ ($0\le m\le n$). Evaluating on
$x^m$ and looking at the leading $x^m$-coefficient gives
$\norm{(H_c-\mu I)^{-1}}\ge |c|_p^{-1}|2m+1-\eta|_p^{-1}$ for every
$m\in\NN$. Taking the supremum over $m\in\NN$ and using density of odd positive
integers in $\Zp$ yields the lower bound $(|\omega|_p d_0)^{-1}$. For the upper
bound, the convergent series $(H_c-\mu I)^{-1}=\sum_{k\ge0}(-\Pi)^k\Lambda^{-1}$ in
Step~3 of Theorem~\ref{thm:osc}, together with $\norm{\Lambda^{-1}}=(|c|_p d_0)^{-1}$
and \eqref{eq:res-B}, gives
\[
\norm{(H_c-\mu I)^{-1}}
\le\norm{\Lambda^{-1}}\sup_{k\ge0}\norm{\Pi^k}
\le\frac{p^{C_t}}{|c|_p d_0}\sup_{k\ge0}p^{b_p s_p(2k)}r^k.
\]
Since $p^{b_p s_p(2k)}\le p(2k+1)$ and $r<1$, the supremum is finite. Scaling
by $|\lambda_c|_p^{-1}$ finishes the proof.
\end{proof}

\section{Comparison of normalizations}\label{app:dict}
To distinguish the parameter in \cite[Example~5.1]{SH2} from the real
threshold $u_0=r_p^4$ used here, write $U_{\rm old}=g\varepsilon_n/(4m)$.
With $g=2d/a$ and $\lambda_c=-1/(2am)$ one obtains
\[
 U_{\rm old}=-d\lambda_c\varepsilon_n,
 \qquad |U_{\rm old}|_p=|d/\lambda_c|_p R^4=u
 \quad\text{if }R^4=|\lambda_c^2\varepsilon_n|_p.
\]
Thus the two size conditions coincide under the indicated choice of radius;
this is not an identification of the two operators. Likewise, setting
$\theta=t\omega$ identifies the condition $|\theta|_p<r_p$ in
\cite[Proposition~4.3]{SH2} with the exponential convergence condition of
Corollary~\ref{cor:expconv} for $r_p^4\le u<r_p^2$. For the fermionic
measure, compare Corollaries~\ref{cor:fermion} and~\ref{cor:trace} with
\cite[Corollary~3.6]{SH2}, noting the normalization $\omega(n+1/2)$ in the
regularized sum.

\section{External inputs}\label{app:proof}
Besides standard facts about $\Cp$ and the open mapping theorem for Banach
spaces over a complete nontrivially valued field \cite{Rooij}, we use
Mahler expansion and the Amice transform \cite{Mahler,Amice} for measures,
Serre's Fredholm theory \cite{Serre} for the spectral consequences of
complete continuity, and one-variable Weierstrass preparation \cite{BGR}
for analytic functions on a closed disc. The comparisons with
\cite{HK,BD,SH2} concern the interpretation and normalization of the
results, not the proof of the oscillator spectrum.

\section*{AI Declaration}

The ideas underlying this work arose while the authors were writing
\cite{HK} and were further developed through their subsequent work
on \cite{BD,SH2}. During the preparation and revision of the manuscript,
the authors consulted AI for suggestions.
AI assistants subsequently helped with the review and revision of
mathematical arguments, language editing, and bibliographic checks.

Lean~4 was used to formally verify five local steps: the polynomial
residual identity in the proof of the derivative spectrum, the
operator-norm lower bound obtained from a nonzero kernel vector,
the uniform counting estimate for a single residue class in a block
of consecutive integers, and the two base-$p$ digit-sum identities
used in the analysis of the equality layer of the oscillator spectrum.
For the higher-order argument, Lean~4 also verified the general
digit-shift and complement identities.

The authors critically reviewed and, where appropriate, revised all
AI-assisted suggestions and tool outputs. They retain full
responsibility for the mathematical arguments, the references,
and the originality, accuracy, integrity and final content of
the manuscript.

\end{document}